\documentclass[preprint,11pt]{elsarticle}
\usepackage[T1]{fontenc}
\usepackage{amsmath,amssymb,amsthm,mathrsfs,bm,booktabs,graphicx}
\usepackage[margin=1in]{geometry}
\usepackage[hidelinks]{hyperref}
\usepackage{microtype,placeins}
\hypersetup{pdftitle={Spectral flow and stability of interface modes in honeycomb photonic crystals},
pdfauthor={Wei Li, Junshan Lin, Hai Zhang},pdfkeywords={Photonic crystals, Interface modes, Spectral flow, Stability}}
\journal{Wave Motion}
\newtheorem{theorem}{Theorem}[section]
\newtheorem{proposition}[theorem]{Proposition}
\newtheorem{lemma}[theorem]{Lemma}
\newtheorem{corollary}[theorem]{Corollary}
\theoremstyle{definition}
\newtheorem{assumption}[theorem]{Assumption}
\newtheorem{remark}[theorem]{Remark}
\newcommand{\eps}{\varepsilon}
\newcommand{\R}{\mathbb R}
\newcommand{\C}{\mathbb C}
\newcommand{\Z}{\mathbb Z}
\newcommand{\T}{\mathbb T}
\newcommand{\bx}{\mathbf x}
\newcommand{\by}{\mathbf y}
\newcommand{\bn}{\mathbf n}
\newcommand{\bp}{\mathbf p}
\newcommand{\be}{\mathbf e}
\newcommand{\bbeta}{\boldsymbol\beta}
\newcommand{\cL}{\mathcal L}
\newcommand{\cC}{\mathcal C}
\newcommand{\cB}{\mathcal B}
\newcommand{\cT}{\mathcal T}
\newcommand{\cS}{\mathcal S}
\newcommand{\cD}{\mathcal D}
\newcommand{\Sf}{\operatorname{Sf}}
\newcommand{\sgn}{\operatorname{sgn}}
\newcommand{\dist}{\operatorname{dist}}
\newcommand{\ess}{\mathrm{ess}}
\newcommand{\per}{\mathrm{per}}
\newcommand{\ran}{\operatorname{ran}}
\newcommand{\ii}{\mathrm i}
\newcommand{\dd}{\,\mathrm d}
\newcommand{\norm}[1]{\left\|#1\right\|}
\newcommand{\X}{\mathcal X}
\newcommand{\V}{\mathcal V}
\newcommand{\bA}{\mathbf A}
\newcommand{\bB}{\mathbf B}
\newcommand{\bC}{\mathbf C}
\newcommand{\bD}{\mathbf D}
\newcommand{\bF}{\mathbf F}

\newcommand{\bH}{\mathbf H}
\newcommand{\bI}{\mathbf I}
\newcommand{\bR}{\mathbf R}

\newcommand{\bsigma}{\boldsymbol{\sigma}}
\allowdisplaybreaks[2]

\newcommand{\bbZ}{\mathbb Z}

\usepackage{xcolor}

\newcommand{\A}{M_A}
\newcommand{\B}{M_B}
\newcommand{\set}{\Pi}
\newcommand{\Span}{\text{span}}
\newtheorem{definition}[theorem]{Definition}

\usepackage{longtable}

\begin{document}
\begin{frontmatter}
\title{Spectral flow and stability of interface modes in honeycomb photonic crystals}
\author[depaul]{Wei Li}
\ead{wei.li@depaul.edu}
\author[auburn]{Junshan Lin}
\ead{jzl0097@auburn.edu}
\author[hkust]{Hai Zhang}
\ead{haizhang@ust.hk}
\address[depaul]{Department of Mathematical Sciences, DePaul University,
Chicago, IL 60614, USA}
\address[auburn]{Department of Mathematics and Statistics, Auburn University,
Auburn, AL 36849, USA}
\address[hkust]{Department of Mathematics, Hong Kong University of Science and
Technology, Clear Water Bay, Kowloon, Hong Kong SAR, China}

\begin{abstract}
We study interface modes between two honeycomb photonic crystals obtained from a common periodic medium with Dirac points, through a spatial-symmetry-breaking perturbation on one side and a time-reversal-symmetry-breaking perturbation on the other. Using a boundary-integral equation formulation, we explicitly compute the spectral flow of the associated family of interface Bloch operators across the common band gap. We show that the spectral flow is $+1$ or $-1$, with its sign determined by the time-reversal-symmetry-breaking perturbation. By the homotopy invariance of spectral flow, we establish the robustness of interface modes under Hermitian and uniformly elliptic perturbations of the medium supported in a strip around the interface. More generally, the spectral flow remains invariant under continuous deformations that preserve a common bulk spectral gap containing the reference energy. We also compute the spectral flow for other interface configurations fomred by the two perturbed media.
\end{abstract}


\end{frontmatter}

\section{Introduction}\label{sec:introduction}
Topological photonic materials are periodic media whose electromagnetic band structures exhibit nontrivial topological phases. An interface between two periodic media with distinct bulk topological properties may support guided modes that propagate along the interface while decaying in the transverse direction \cite{raghu2008}. These guided modes are referred to as interface modes (or edge modes), and they arise from the topological properties of the underlying bulk media. A central question in topological photonics is whether such interface modes exist and, if so, whether they persist under perturbations of the medium. The mathematical theory for the existence of interface modes has been developed for various partial differential operators in honeycomb structures. In particular, the works \cite{flw2016,ltwz2019,dw2020} established the existence of interface modes for Schr\"{o}dinger and strongly elliptic operators, with the interface modeled by a smooth and slowly varying domain wall. More recently, the existence of interface modes at sharp material interfaces has been investigated in the context of topological photonic crystals \cite{linzhang2022, li2024, li2026}. Interface modes bifurcating from a Dirac point have also been analyzed in waveguides \cite{qiu2026cms}, including a setting in which no band gap opens \cite{qiu2026jfa}. Stability is usually understood through index theory and the homotopy invariance of spectral flow \cite{phillips1996,blp2005}. In particular, Fredholm-index formulations of interface transport and its topological protection have been developed for Dirac operators in \cite{bal2019bulk,bal2019protection} and subsequently extended to elliptic Hamiltonians in~\cite{quinnbal2024}.  Related formulations of bulk--edge correspondence have been established for operators that are periodic away from an interface \cite{drouot2021}, for disordered continuous systems \cite{bournerennie2018}, and for finite photonic structures \cite{qiuzhang2025}. The propagation of interface modes along curved interfaces and their stability under geometric deformations have also been investigated in \cite{baletal2023,ludewigthiang2022}. In the context of photonic media, the relationship among electric, magnetic, and electromagnetic Chern numbers has been studied in \cite{denittislein2020}, while the existence and stability of interface modes in one-dimensional photonic crystals have been analyzed in \cite{linzhang2022}. These results provide complementary perspectives on bulk--edge correspondence and topological protection in continuum systems.

In this work, we investigate the stability of interface modes in two-dimensional topological photonic crystals through an explicit computation of the spectral flow of the associated family of interface Bloch operators. 

We consider a periodic photonic honeycomb that possesses horizontal-reflection and time-reversal symmetry. These symmetries generically give rise to Dirac points at the high-symmetry quasimomenta $K_+$ and $K_-$, the two inequivalent corners of the Brillouin zone, also known as the ``vallyes" (see Assumption~\ref{ass:bulk} and Proposition~\ref{prop:dirac}). 
We then perturb this high-symmetry honecomb material by breaking either the reflection symmetry or the time reversal symmetry.  Under the global no-fold assumption \eqref{eq:global-isolation}, which can be verified numerically case-by-case, a band gap will generically be generated around the Dirac frequency (see Assumption~\ref{ass:mass} and Lemma~\ref{lem:dispersion}).
We then place two perturbed media along a line, forming a sharp interface, and refer to the wave operator on this interface structure the interface operator. 
Upon a Floquet transform along the direction of the edge, the common band gap of the two bulk media around the Dirac frequency becomes a gap in the essential spectrum of the interface operator, and modes that are localized along the interface and quasiperiodic along the interface correspond to eigenvalues of the Floquet interface operator. 

As the quasimomentum along the edge direction varies over one period, the corresponding eigenvalue branches may cross a fixed reference energy within the gap of essential spectrum. The spectral flow is the net signed number of such crossings, counted with multiplicity, with upward crossings contributing positively and downward crossings negatively. Its homotopy invariance provides a mechanism for establishing the persistence of interface modes under perturbations in which the gap of the essential spectrum persists~\cite{doll2023spectral}. 
More precisely, the spectral flow is invariant under continuous deformations of the coefficients that preserve uniform ellipticity, periodicity along the interface, and the common bulk spectral gap. In particular, this stability applies to arbitrary admissible coefficient perturbations supported in a strip of finite width around the interface, without requiring the perturbed interface to retain its original sharp structure, as shown in Theorems~\ref{thm:fixed} and \ref{thm:deform}.

In~\cite{dw2020}, spectral flow of a Schr\"odinger operator with an interface formed by slow-varying domain wall potentials has been calculated and the homotopy stability of spectral flow was described. In comparison, our current paper calculates the spectral flow of a different specific structure with a sharp interface.
In our previous work \cite{li2024,li2026}, the existence of interface modes near the Dirac points for these interface configurations were established. The objective of the this work is to go beyond the local existence theory and determine the spectral flow over an entire period of the parallel quasimomentum, thereby establishing the topological stability of the interface modes. 
In terms of novel aspects of the analysis, we derive a scalar equivalent condition for the edge modes in Lemma~\ref{lem:scalar}, and show the convergence of the boundary integral operators in the language of resolvents, which is presented in \ref{app:uniform}.

Our analysis combines a spectral analysis through boundary integral operators near the Dirac points with a resolvent estimate away from them. Close to each Dirac point, the boundary integral operators reduces to finite dimensional operators in the small-perturbation limit. Through Gohberg-Sigal theory or Rouch\'e's theorem, we can explicitly compute the shapes of the dispersion curves and find the contribution to the spectral flow. Away from the Dirac points, a resolvent estimate shows that no crossings occur.  For clarity of the presentation, we carry out the spectral flow computation for a sharp zigzag interface with a real, spatial-symmetry-breaking perturbation on the left and a time-reversal-breaking perturbation on the right. We show that the total spectral flow is $+1$ or $-1$, with the sign determined by the perturbation on the right and by the orientation of the interface, as stated in Theorem~\ref{thm:flow}. We summarize the results for other combinations of symmetry-breaking perturbations in Remark~\ref{rem:other-assignments} without repeating the computations.

The rest of the paper is organized as follows. In Section~\ref{sec:model}, we introduce the model and state the main results. In Section~\ref{sec:fibers}, we display some well-known properties on the interface Bloch operators, and 
show that no eigenvalue crosses the Dirac energy away from the Dirac points.
In Section~\ref{sec:boundary}, we present a characterization of edge modes in terms of boundary integral operators and provide their limits when the perturbations are weak. These results resemble the ones in~\cite{li2024}, with
an updated proof of the convergence in the language of resolvents presented in \ref{app:uniform}.
In Section~\ref{sec:count}, we derive a new scalar criterion for the existence of edge modes near the Dirac points, and use it to complete the crossing counts. Section~\ref{sec:stability} proves the stability results.

\section{The mathematical model and main results}\label{sec:model}
In this section, we will introduce the models for the high-symmetry honeycomb structure, the two classes of perturbed honeycomb structures, the interface operator, and some basics notations in spectral flow. 
Our main results are stated in Section~\ref{sec:results}.

\subsection{The periodic wave operator over the high-symmetry honeycomb lattice}\label{sec:lattice}

\begin{figure}[h]
\begin{center}
\includegraphics[height=4.6cm]{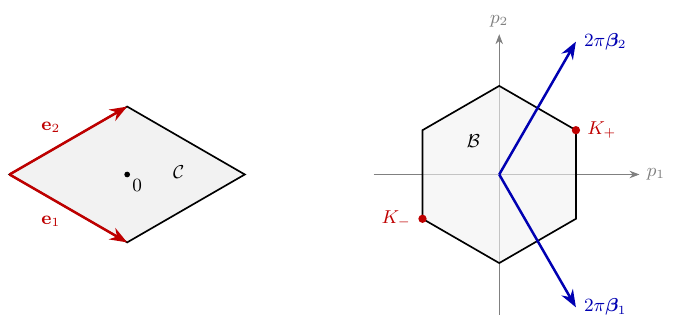}
\caption{The fundamental cell $\cC$ (left) and the Brillouin zone $\cB$ with the Dirac quasimomenta $K_\pm$ (right).}
\label{fig:periodic_cell}
\end{center}
\end{figure}

The honeycomb lattice is given by $\Lambda := \bbZ \be_1 \oplus  \bbZ \be_2$,
where the lattice vectors are
\begin{equation}\label{eq:lattice_vectors}
 \be_1=\Bigl(\frac{\sqrt3}{2},-\frac12\Bigr)^T,\qquad \be_2=\Bigl(\frac{\sqrt3}{2},\frac12\Bigr)^T.
\end{equation}
We will work with the fundamental cell
\[
 \cC:= \{ \ell_1 \be_1 + \ell_2 \be_2 :  \ell_1, \ell_2\in [-1/2,1/2) \},
\]
as illustrated in Figure \ref{fig:periodic_cell} (left). The dual vectors that satisfy $\bbeta_i\cdot\be_j=\delta_{ij}$ are
\[
 \bbeta_1=\Bigl(\frac{1}{\sqrt3},-1\Bigr)^T,\qquad \bbeta_2=\Bigl(\frac{1}{\sqrt3},1\Bigr)^T.
\]
The reciprocal lattice is $\Lambda^* = 2\pi\bbZ \bbeta_1 \oplus 2\pi\bbZ \bbeta_2$. The Brillouin zone, which is the hexagon-shaped fundamental cell of $\Lambda^*$, is denoted by $\cB$ and shown in Figure \ref{fig:periodic_cell} (right). 
The two inequivalent high-symmetry points of the Brillouin zone are the two vertices
\[
 K_+:=2\pi\Bigl(\frac{1}{\sqrt3},\frac13\Bigr)^T=2\pi\Bigl(\frac{1}{3}\bbeta_1+\frac{2}{3}\bbeta_2\Bigr),\qquad K_-:=-K_+.
\]
For brevity, we write $K_\nu$ with $\nu\in\{+,-\}$, and identify $\nu$ with $+1$ or $-1$ when it appears as a factor. 
For the discussion of interface operators along the zigzag interface $\be_2$, define
\begin{equation}\label{eq:valleys}
 k_\nu:=K_\nu\cdot\be_2 \pmod{2\pi},\qquad\text{so that}\qquad k_+=\frac{4\pi}{3},\quad k_-=\frac{2\pi}{3}\quad\text{in }[0,2\pi).
\end{equation}
We call $k_\pm$ the projected Dirac quasimomenta.

Throughout this paper, we will consider transverse magnetic (TM) electromagnetic waves in a material in three dimensions that is invariant in one direction, in which the electric vectors are in the plane of propagation.
Such waves are described by the divergence operator $\cL_{\bA}:=-\nabla\cdot \bA\nabla$, where 
$\bA \in L^\infty(\R^2;\mathbb C^{2\times2})$ is a Hermitian, uniformly positive definite and $\Lambda$-periodic matrix. When $\bA$ is periodic with respect to the honeycomb lattice $\Lambda$, for each quasimomentum $\bp\in\cB$,
the corresponding Bloch operator, which acts on $\Lambda$-periodic functions, is defined by
\begin{equation}\label{eq:bulk_Bloch}
\cL_{\bA}(\bp):=-(\nabla+\ii\bp)\cdot \bA(\nabla+\ii\bp).
\end{equation}

The high-symmetry honeycomb structure satisfies the assumptions below. 
\begin{assumption}[High-symmetry honeycomb]\label{ass:bulk}
We write $\mathcal L_0(\mathbf p)=\mathcal L_{\mathbf A_0}(\mathbf p)$ and assume the following. The tensor $\bA_0\in L^\infty(\R^2;\R^{2\times2})$ is real symmetric, $\Lambda$-periodic and uniformly positive definite. 
\begin{itemize}
\item[(i)] (Symmetry) $\bA_0$ satisfies
\[
 \bA_0(\bR^{-1}\bx)=\bR^{-1}\bA_0(\bx)\bR,\qquad
 \bA_0(\bF\bx)=\bF \bA_0(\bx)\bF,
\]
where $\bR$ is the clockwise rotation matrix with an angle of $\frac{2\pi}{3}$ and $\bF$ the reflection matrix about the $x_2$-axis:
\begin{equation}\label{eq:RF}
\bR\bx := 
\begin{pmatrix}-\frac{1}{2} & \frac{\sqrt3}{2} \\ -\frac{\sqrt3}{2} & -\frac{1}{2}\end{pmatrix}\bx,
\quad
\bF \bx := \begin{pmatrix} -1&0 \\ 0 &1\end{pmatrix}\bx.
\end{equation}
\item[(ii)] (Nondegeneracy) Let $\tau=e^{\ii2\pi/3}$. For $n\in\{0,1,2\}$, let
\[
 H^1_{K_+,n}:=\bigl\{u\in H^1_{\rm loc}(\R^2):\ u(\bx+\be_j)=e^{\ii K_+\cdot\be_j}u(\bx),\ j=1,2,\quad
 u(\bR^{-1}\bx)=\tau^n u(\bx)\bigr\}.
\]
Assume there is a $\lambda_*>0$ which is a simple eigenvalue of $-\nabla\cdot\bA_0\nabla$ restricted to $H^1_{K_+,1}$, 
and is not an eigenvalue of its restriction to $H^1_{K_+,0}$. We denote by $w_1\in H^1_{K_+,1}$ an eigenfunction for $\lambda_*$ normalized by $\|w_1\|_{L^2(\cC)}=1$. Define $w_2(\bx):=w_1(\bF\bx)$. Assume
\begin{equation}\label{eq:slope}
 m_*:=\frac12\left|\overline{\Bigl\langle w_1,\Bigl(\bA_0\frac{1}{\ii}\nabla+\frac{1}{\ii}\nabla\cdot\bA_0\Bigr)w_2\Bigr\rangle_{\cC}}\cdot\begin{pmatrix}1\\ \ii\end{pmatrix}\right|\neq0.
\end{equation}
Here $\bigl(\bA_0\frac{1}{\ii}\nabla+\frac{1}{\ii}\nabla\cdot\bA_0\bigr)w$ denotes the vector with components $\frac{1}{\ii}(\bA_0\nabla w)_j+\frac{1}{\ii}\nabla\cdot(\mathbf a_jw)$, $j=1,2$, where $\mathbf a_j$ is the $j$-th column of $\bA_0$, and the pairing $\langle f,g\rangle_{\cC}:=\int_{\cC}\overline{f}g$ is understood as the dual paring between $H^s(\cC)$ and $H^{-s}(\cC)$.
\item[(iii)] (Global no-fold) There are no other Bloch modes at the energy $\lambda_*$. That is, for $\bp\in\R^2$,
\begin{equation}\label{eq:global-isolation}
\lambda_*\in\sigma(\cL_0(\bp))
\quad\Longleftrightarrow\quad
\bp\in(K_++\Lambda^*)\cup(K_-+\Lambda^*).
\end{equation}
\end{itemize}
\end{assumption}
\begin{remark}
Assumption~\ref{ass:bulk}(iii) requires that no $\bp$ apart from $K_\pm$ attains the Dirac energy $\lambda_*$. This requirement ensures that a global gap around $\lambda_*$ is opened, and is stronger than the no-fold assumption along $K_\pm+\ell\bbeta_1$ in~\cite{flw2016,li2024,li2026}. Numerical evidence indicates that  
it holds for photonic crystals consisting of reasonably high-contrast dielectric materials.
\end{remark}

Under Assumption~\ref{ass:bulk} (i)--(ii), the band structure of the bulk Bloch operator $\mathcal L_0(\mathbf p)$ exhibits Dirac points at $(K_+,\lambda_*)$ and $(K_-,\lambda_*)$.

\begin{proposition}[Dirac points {\cite[Theorem~9]{li2026}}]\label{prop:dirac}
The number $\lambda_*$ is a double eigenvalue of both $\mathcal L_0(K_+)$ and $\mathcal L_0(K_-)$. Moreover, the dispersion relation 
near each Dirac quasimomentu $(K_\pm,\lambda_*)$ satisfies
\begin{equation}\label{eq:Dirac}
(\lambda-\lambda_*)^2
= m_*^2|\mathbf p-K_\pm|^2
+O(|\mathbf p-K_\pm|^3),
\end{equation}
with $m_*>0$ given by \eqref{eq:slope}. The Bloch eigenspace associated with $\lambda_*$ at $K_+$ is spanned by the functions $w_1,w_2$ of Assumption~\ref{ass:bulk}(ii), which satisfy $\|w_i\|_{L^2(\cC)}=1$ and 
\begin{equation}\label{eq:rotaion}
w_1(\bR^{-1}\bx)=\tau w_1(\bx),\quad w_2(\bR^{-1}\bx)=\overline{\tau} w_2(\bx),\quad w_2(\bx)=w_1(\bF \bx).
\end{equation}
The corresponding eigenspace at $K_-$ is spanned by
\begin{equation}\label{eq:onetwo}
w_1'(\mathbf x):=\overline{w_2(\mathbf x)},
\qquad
w_2'(\mathbf x):=\overline{w_1(\mathbf x)}.
\end{equation}
\end{proposition}

We call $(w_1,w_2)$ and $(w_1',w_2')$ the \emph{rotation bases} at $K_+$ and $K_-$, respectively, and denote their $\Lambda$-periodic parts by
\begin{equation}\label{eq:periodic-parts}
 \widetilde w_{r,+}(\bx)=e^{-\ii K_+\cdot\bx}w_r(\bx),\qquad
 \widetilde w_{r,-}(\bx)=e^{-\ii K_-\cdot\bx}w_r'(\bx),\qquad r=1,2.
\end{equation}



\subsection{The perturbed periodic media and the interface structure}
We now introduce two classes of perturbations to the high-symmetry honeycomb structure, one braking the reflection symmetry and one breaking the time-reversal symmetry.
\begin{assumption}[Perturbed media]\label{ass:perturbation} We introduce the two one-parameter families of material tensors
\[
 \bA^{\mathrm{SPB}}(\eta_1),\qquad
 \bA^{\mathrm{TRB}}(\eta_2),\quad \eta_1,\eta_2\in\mathbb R.
\]
For real $\eta_1,\eta_2$ in a neighborhood of the origin, the tensors
$\bA^{\mathrm{SPB}}(\eta_1)$ and $\bA^{\mathrm{TRB}}(\eta_2)$ are Hermitian, $\Lambda$-periodic, and
rotation invariant in the sense of the first identity in Assumption~\ref{ass:bulk}(i), with $\bA^{\mathrm{SPB}}(0)=\bA^{\mathrm{TRB}}(0)=\bA_0$. The map
$\eta_1\mapsto \bA^{\mathrm{SPB}}(\eta_1)$ and $\eta_2\mapsto \bA^{\mathrm{TRB}}(\eta_2)$ are $C^2$
with values in $L^\infty_{\rm per}(\mathbb R^2;\mathbb C^{2\times2})$.
Its first derivatives
\[
 \bC=\partial_{\eta_1} \bA^{\mathrm{SPB}}(0),\qquad
 \bB=\partial_{\eta_2} \bA^{\mathrm{TRB}}(0)
\]
satisfy
\begin{itemize}
    \item [(i)] $\overline{\bC}=\bC$, $\overline \bB=-\bB$;
    \item [(ii)] $\mathbf Q(\bF\bx)=-\bF\mathbf Q(\bx)\bF$ for $\mathbf Q=\bC$ and $\mathbf Q=\bB$.
\end{itemize}
The superscripts SPB and TRB refer to spatial-symmetry-breaking and time-reversy-symmetry-breaking respectively.
\end{assumption}
This is the two-parameter family of perturbed media considered in~\cite{li2026}. 
In particular,
\[
\bA^{\mathrm{SPB}}(\eta_1)
=\bA_0+\eta_1\bC+O((|\eta_1|^2),\quad
\bA^{\mathrm{TRB}}(\eta_2)=\bA_0+\eta_2 \bB
+O(|\eta_2|^2)
\quad\hbox{in }L^\infty_{\rm per}(\mathbb R^2;\mathbb C^{2\times2}).
\]

We will use materials from these two classes to form interfaces and consider the weak perturbation limit. In the limit, we require that the ratio between the sizes of the perturbations on either sides of the interface be independent of $\eps$.   
Thus we set 
\begin{equation}\label{eq:eps}
\eta_1=\eps a\quad \text{and}\quad \eta_2=\eps b,
\end{equation} 
with fixed nonzero real constants $a,b$ and a small parameter $\eps>0$.
For sufficiently small $\eps$,
both tensors satisfy, almost everywhere,
\begin{equation}\label{eq:ellipticity}
 a_{\min}|\xi|^2\leq\overline\xi\cdot \bA(\bx)\xi
             \leq a_{\max}|\xi|^2,\qquad \xi\in\C^2,
 \quad \bA\in\{\bA^{\mathrm{SPB}}(\eps a),\bA^{\mathrm{TRB}}(\eps b)\}.
\end{equation}
The corresponding bulk operators are
\begin{equation}\label{eq:twoBulk}
 \cL^{\mathrm{SPB}}_\eps=-\nabla\cdot \bA^{\mathrm{SPB}}(\eps a)\nabla,
 \qquad
 \cL^{\mathrm{TRB}}_\eps=-\nabla\cdot \bA^{\mathrm{TRB}}(\eps b)\nabla,
\end{equation}
with bulk Bloch operators
$\cL^{\mathrm{SPB}}_\eps(\bp)$ and
$\cL^{\mathrm{TRB}}_\eps(\bp)$ defined as in \eqref{eq:bulk_Bloch}.

Introduce the first-order perturbation coefficients
\begin{equation}\label{eq:coefficients}
\begin{aligned}
 \theta_*&:=\left\langle\widetilde w_{2,+},
 (\bbeta_1\cdot\nabla_\bp\cL_0)(K_+)
                  \widetilde w_{1,+}\right\rangle_{\cC},
 &v&:=|\theta_*|,\\
 t_1&:=\int_\cC\overline{\nabla w_1}\cdot\bC\nabla w_1\dd\bx,
 &t_2&:=\int_\cC\overline{\nabla w_1}\cdot \bB\nabla w_1\dd\bx.
\end{aligned}
\end{equation}
It is shown in \cite{li2026} that $t_1,t_2\in\R$ and $v>0$. From \eqref{eq:bands} below, we observe that the constant $m_*$ in Proposition~\ref{prop:dirac} equals $\sqrt3\,v/2$.

The following assumption combined with Lemma~\ref{lem:dispersion} implies that both perturbations open a band gap around $\lambda_*$ along $K_\pm+\ell\bbeta_1$.
\begin{assumption}[Nonzero splitting]\label{ass:mass}
The two constants $t_1$ and $t_2$ are nonzero.
\end{assumption}

Let $\bsigma_1,\bsigma_2,\bsigma_3$ be the Pauli matrices
\[
 \bsigma_1=\begin{pmatrix}0&1\\1&0\end{pmatrix},\quad
 \bsigma_2=\begin{pmatrix}0&-\ii\\\ii&0\end{pmatrix},\quad
 \bsigma_3=\begin{pmatrix}1&0\\0&-1\end{pmatrix}.
\]

We have Proposition~\ref{prop:bloch} and Lemma~\ref{lem:dispersion} from \cite[Proposition~10]{li2026}. 
\begin{proposition}\label{prop:bloch}
Suppose Assumptions~\ref{ass:bulk} and~\ref{ass:perturbation} hold. Define $[\mathcal T]_\nu :=(\langle\widetilde w_{r,\nu},
\mathcal T\widetilde w_{s,\nu}\rangle_\cC)_{r,s=1}^2$. Then
\begin{equation}\label{eq:bloch-derivatives}
 \begin{aligned}
 \relax[ (\bbeta_1\cdot\nabla_\bp\cL_0)(K_\nu)]_\nu
 &=\nu\begin{pmatrix}0&\overline{\theta_*}\\\theta_*&0\end{pmatrix},\\
 [ (\bbeta_2\cdot\nabla_\bp\cL_0)(K_\nu)]_\nu
 &=\nu\begin{pmatrix}0&\tau\overline{\theta_*}\\
                  \overline\tau\theta_*&0\end{pmatrix},\\
 [\left.\partial_\eps\cL^{\mathrm{SPB}}_\eps(K_\nu)\right|_{\eps=0}]_\nu
 &=\nu m_{\mathrm{SPB}}\bsigma_3,\\
 [\left.\partial_\eps\cL^{\mathrm{TRB}}_\eps(K_\nu)\right|_{\eps=0}]_\nu
 &=m_{\mathrm{TRB}}\bsigma_3,
 \end{aligned}
\end{equation}
where
\begin{equation}\label{eq:masses}
 m_{\mathrm{SPB}}:=t_1a,\qquad m_{\mathrm{TRB}}:=t_2b.
\end{equation}
Define
\[
 \bD_\nu(\ell,\mu):=\nu
 \begin{pmatrix}
 0&\overline{\theta_*}(\ell+\tau\mu)\\
 \theta_*(\ell+\overline\tau\mu)&0
 \end{pmatrix},\qquad \rho:=|\eps|+|\ell|+|\mu|.
\]
For $\bp=K_\nu+\ell\bbeta_1+\mu\bbeta_2$, there holds
\begin{equation}\label{eq:rotation-matrix}
 \begin{aligned}
 \relax[\cL^{\mathrm{SPB}}_\eps(\bp)]_\nu
 &=\lambda_*\bI_2+\bD_\nu(\ell,\mu)+\eps\nu m_{\mathrm{SPB}}\bsigma_3+O(\rho^2),\\
 [\cL^{\mathrm{TRB}}_\eps(\bp)]_\nu
 &=\lambda_*\bI_2+\bD_\nu(\ell,\mu)+\eps m_{\mathrm{TRB}}\bsigma_3+O(\rho^2).
 \end{aligned}
\end{equation}
\end{proposition}

\begin{lemma}[Perturbed dispersion and common gap]\label{lem:dispersion}
Suppose Assumptions~\ref{ass:bulk} and~\ref{ass:perturbation} hold. For small real $\eps,\ell,\mu$, the two Bloch eigenvalues of $\cL^{\mathrm{SPB}}_\eps(\bp)$ and $\cL^{\mathrm{TRB}}_\eps(\bp)$
near $\lambda_*$ at $\bp=K_\nu+\ell\bbeta_1+\mu\bbeta_2$ are
\begin{equation}\label{eq:bands}
 \begin{aligned}
 \lambda^{\mathrm{SPB}}_\pm(\bp)
 &=\lambda_*\pm\sqrt{v^2(\ell-\mu/2)^2+\tfrac34v^2\mu^2
                         +\eps^2m_{\mathrm{SPB}}^2}+O(\rho^2),\\
 \lambda^{\mathrm{TRB}}_\pm(\bp)
 &=\lambda_*\pm\sqrt{v^2(\ell-\mu/2)^2+\tfrac34v^2\mu^2
                         +\eps^2m_{\mathrm{TRB}}^2}+O(\rho^2),
 \end{aligned}
\end{equation}
where $\rho=|\eps|+|\ell|+|\mu|$. The constants are uniform for
both media and both valleys in a fixed small neighborhood of the origin.
If, in addition, Assumption~\ref{ass:mass} holds, then for $M_*:=\min\{|m_{\mathrm{SPB}}|,|m_{\mathrm{TRB}}|\}$, for each fixed $d\in(0,1)$
and all sufficiently small $\eps>0$,
\begin{equation}\label{eq:gap}
 I_\eps=(\lambda_*-d\eps M_*,\lambda_*+d\eps M_*)
\end{equation}
is a common spectral gap of $\cL^{\mathrm{SPB}}_\eps$ and
$\cL^{\mathrm{TRB}}_\eps$.
\end{lemma}

\begin{figure}[t]
\centering
\includegraphics[width=.91\textwidth]{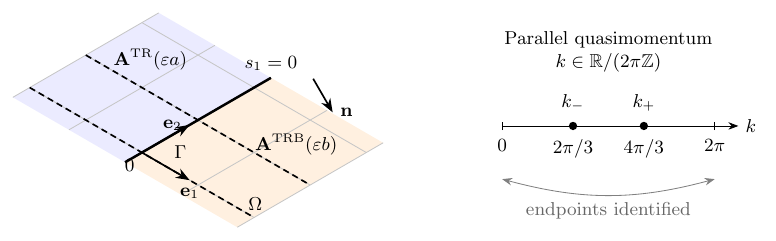}
\caption{Coordinates for the interface structure. The tensor
$\bA^{\mathrm{SPB}}(\eps a)$ occupies $s_1<0$, and
$\bA^{\mathrm{TRB}}(\eps b)$ occupies $s_1>0$. The parallel
quasimomentum is $k\in\R/(2\pi\Z)$, and the projected Dirac quasimomenta
are $k_-=2\pi/3$ and $k_+=4\pi/3$.}
\label{fig:geometry}
\end{figure}

Next, we glue the two periodic media above along $\be_2$, which is known as a zigzag interface. In the basis of $\be_i$, $\bx$ is represented by,  
\begin{equation}\label{eq:xine}
\bx=s_1\be_1+s_2\be_2,\quad \text{where}\; s_j=\bbeta_j\cdot\bx.
\end{equation}
We consider the interface structure which has the following material tensor
\begin{equation}\label{eq:interface}
 \bA^{\mathrm{int}}_\eps(\bx)=
 \begin{cases}
 \bA^{\mathrm{SPB}}(\eps a)(\bx),&s_1<0,\\
 \bA^{\mathrm{TRB}}(\eps b)(\bx),&s_1>0.
 \end{cases}
\end{equation}
The corresponding elliptic operator is called the interface operator and is denoted by $\cL^{\mathrm{int}}_\eps:=-\nabla\cdot \bA^{\mathrm{int}}_\eps\nabla$.
This interface structure is periodic in $\be_2$, with the fundamental cell being the strip region
\[
 \Omega=\{s_1\be_1+s_2\be_2:s_1\in\R,\ 0\leq s_2<1\}.
\]
We denote by $\Gamma=\{s_2\be_2:-1/2\leq s_2<1/2\}$ one period of the interface $\{s_1=0\}$, and by
$\bn=\bbeta_1/|\bbeta_1|=(1/2,-\sqrt3/2)^T$ its unit normal, which points to the right, the direction of increasing~$s_1$.
Figure~\ref{fig:geometry} shows the coordinates and the projected Dirac quasimomenta.

Let $H^1_k(\Omega)$ be the space of locally $H^1$ functions satisfying
$u(\bx+\be_2)=e^{\ii k}u(\bx)$ and
$\norm{u}_{H^1(\Omega)}<\infty$. An interface mode is a nonzero
$u\in H^1_k(\Omega)$ satisfying
\begin{equation}\label{eq:mode}
 \int_\Omega\overline{\nabla w}\cdot
 \bA^{\mathrm{int}}_\eps\nabla u\dd\bx
 =\lambda\int_\Omega\overline w u\dd\bx,
 \qquad \forall w\in H^1_k(\Omega).
\end{equation} 
It will be shown in Proposition~\ref{prop:localization} that for an eigenvalue $\lambda$ in the bulk gap $I_\eps$~\eqref{eq:gap}, the eigenmode $u$ decays exponentially in $\Omega$ as $|s_1|\to\infty$.

\subsection{The interface Bloch operators }\label{sec:interface}
In this subsection, we carefully specify the interface Bloch operators, including their domains.

Let $\mathbf A$ be a bounded, Hermitian, uniformly elliptic tensor that is periodic in the $\mathbf e_2$ direction. For each $k\in\mathbb R$, we define the sesquilinear form
\begin{equation}\label{eq:form}
q_{\mathbf A,k}[u,w]
=\int_\Omega
\overline{(\nabla+\ii k\boldsymbol\beta_2)u}\cdot
\mathbf A(\nabla+\ii k\boldsymbol\beta_2)w\,d\mathbf x,
\qquad u,w\in \V:=H^1_\per(\Omega).
\end{equation}
This form  determines a unique densely-defined self-adjoint operator $\mathcal L_{\mathbf A}(k):\mathcal D(\mathcal L_{\mathbf A}(k))\subset L^2(\Omega)\to L^2(\Omega)$
\begin{equation}\label{eq:edge_Bloch}
\cL_{\bA}(k) u =-(\nabla+\ii k\be_2)\cdot \bA(\nabla+\ii k\be_2) u.
\end{equation}
which we call interface Bloch operator,
where
\begin{equation}\label{eq:domain_ess}
\mathcal D(\mathcal L_{\mathbf A}(k))
=\left\{u\in \V:
-(\nabla+\ii k\boldsymbol\beta_2)\cdot
\mathbf A(\nabla+\ii k\boldsymbol\beta_2)u
\in L^2(\Omega)\right\}.
\end{equation}
This form also defines a unique bounded operator $\tilde{\mathcal  L}_{\mathbf A}(k):H^1_\per(\Omega)=\V\to H^{-1}_\per(\Omega)=\V^*$.
It is well known that the essential spectrum of $\mathcal L_{\mathbf A}(k)$ is the same as the set of $\lambda$ such that $\tilde{\mathcal  L}_{\mathbf A}(k)-\lambda$ is not Fredholm, and $\mathcal L_{\mathbf A}(k)$ and $\tilde{\mathcal  L}_{\mathbf A}(k)$ have the same eigenvalues.

For the interface structure with the medium tensor defined in \eqref{eq:interface}, we denote the corresponding interface Bloch operator by
\begin{equation}\label{eq:interface_Bloch_opt}
\mathcal L_\varepsilon(k)
:=\mathcal L_{\mathbf A_\varepsilon^{\mathrm{int}}}(k).
\end{equation}
We have that $u$ is an eigenfunction of $\mathcal L_\varepsilon(k)$ with eigenvalue $\lambda$ in the common bulk gap, if and only if $e^{\ii ks_2}u$ is an interface mode satisfying \eqref{eq:mode}.

Note that for a $\Lambda$-periodic material tensor $\mathbf A$, the operator $\mathcal L_{\mathbf A}(k)$ defined in~\eqref{eq:edge_Bloch}  acts on functions defined on the infinite strip $\Omega$, and the  operator $\mathcal L_{\mathbf A}(\mathbf p)$ defined in~\eqref{eq:bulk_Bloch}, acts on periodic functions on~$\cC$. We have the decomposition
\begin{equation}\label{eq:strip-spectrum}
 \sigma(\mathcal L_{\mathbf A}(k))=\bigcup_{\ell\in[-\pi,\pi]}
 \sigma\bigl(\mathcal L_{\mathbf A}(\ell\bbeta_1+k\bbeta_2)\bigr).
\end{equation}
In particular, when $k=k_\nu+\mu$, we have $\ell\bbeta_1+k\bbeta_2=\ell\bbeta_1+(k_\nu+\mu)\bbeta_2=K_\nu+\ell\bbeta_1+\mu\bbeta_2$.

\subsection{Spectral flow for the interface Bloch operators}\label{sec:sf}
In this subsection, we introduce the definition of spectral flow for the family of Bloch interface operators $\mathcal L_\varepsilon(k)$, $k\in[0,2\pi]$.

The definition of spectral flow for a gap-continuous path of self-adjoint Fredholm operators is defined as follows
\begin{definition}[\cite{blp2005}]
Let $T(t)$, $t\in[0,1]$, be a family of continuous sefl-adjoint Fredholm operators in the gap topology. 
Choose a partition $0=t_0<t_1<\cdots<t_N=1$ and constants $a_j>0$ such that $\pm a_j$ lie in the resolvent set of $T(t)$ , for every $t\in[t_{j-1},t_j]$, and the spectral projection $\mathbf 1_{[-a_j,a_j]}(T(t))$ has finite rank. The spectral flow of this path is defined by 
\begin{equation}\label{eq:sf-def}
\operatorname{Sf}(t\in[0,1]\to T(t))
=\sum_{j=1}^N
\left[
\dim\operatorname{ran}\mathbf 1_{[0,a_j)}(T(t_j))
-
\dim\operatorname{ran}\mathbf 1_{[0,a_j)}(T(t_{j-1}))
\right].
\end{equation}
\end{definition}
A few remarks are in place.
\begin{remark}[\cite{blp2005,robbin1995spectral}]
(i) The interval $[0,1]$ for $t$ can be replaced by other finite closed intervals.\\
(ii) For self-adjoint operators $T(t)$,  continuity in the gap topology is equivalent to the continuity of the resolvent $(T(t)+\ii)^{-1}$ in the norm topology.\\
(iii)  The definition is independent of the partition and spectral cutoffs and remains valid even when the operators have nontrivial kernels at the endpoints.\\
(iv) Suppose $0\notin\sigma(T(0))\cup\sigma(T(1))$.
If in addition, 
there are only finitely many $t\in(0,1)$ satisfy $0\in\sigma(T(t))$, and each $t\in (0,1)$ such that  $0\in\sigma(T(t))$ is a regular crossings in the sense of \cite{robbin1995spectral}, then the spectral flow reduces to the sum of the signed (positive for upward) crossing of eigenvalues of $T(t)$ with $0$ counted with multiplicity. 
Here, when the branches of eigenvalues of $\lambda_j(t)$ of $T(t)$ are all simple, regular crossing is equivalent to $\lambda'_j(t)\neq0$ when $\lambda_j(t)=0$.
\end{remark}
An important property of spectral flow is its invariance under continuous deformations. More precisely, let $T(\vartheta,k)$ be a jointly gap-continuous family of self-adjoint Fredholm operators on $[0,1]\times[0,2\pi]$. It holds~\cite{phillips1996,blp2005,doll2023spectral}
\begin{equation}\label{eq:homotopy}
\begin{aligned}
\operatorname{Sf}\big(k\in[0,2\pi]\to T(0,\cdot)\big)
+\operatorname{Sf}\big(\theta\in[0,1]\to T(\cdot,2\pi)\big) 
-\operatorname{Sf} \big(k\in[1,2\pi]\to T(1,\cdot)\big)
\\-\operatorname{Sf}\big(\theta\in[0,1]\to T(\cdot,0)\big) =0.
\end{aligned}
\end{equation}
In the special case that $T(\theta,0)$ and $T(\theta,2\pi)$ have the same spectrum for all $\theta$, the above equation reduces to
\begin{equation}\label{eq:homotopy1}
\operatorname{Sf}\big(k\in[0,2\pi]\to T(0,\cdot)\big) 
=\operatorname{Sf} \big(k\in[1,2\pi]\to T(1,\cdot)\big)
.
\end{equation}

For a fixed reference energy $E$ in the common bulk gap $I_\varepsilon$, it is obvious that $\mathcal L_\varepsilon(k)-E$ are sefl-adjoint Fredholm operatos for $k\in[0,2\pi]$. We will show in Lemma~\ref{lem:continuity} that they are also continuous in the gap topology. Thus we can define the following spectral flow
\[
\operatorname{Sf}(\mathcal L_\varepsilon,E)
:=\operatorname{Sf}\left\{k\in[0,2\pi]
\to\mathcal L_\varepsilon(k)-E
\right\}.
\]

\subsection{Main results}\label{sec:results}
We are now ready to state our main result on the spectral flow of the interface structure.

\begin{theorem}[The spectral flow of the interface structure \eqref{eq:interface}]\label{thm:flow}
Suppose Assumptions~\ref{ass:bulk}--\ref{ass:mass} hold. Consider the interface structure \eqref{eq:interface}, with $\mathbf A^{\mathrm{SPB}}(\varepsilon a)$ on the left and $\mathbf A^{\mathrm{TRB}}(\varepsilon b)$ on the right. Fix $d\in(0,1)$ and let $I_\varepsilon$ be the common bulk gap defined in \eqref{eq:gap}. Then there exists $\varepsilon_0>0$ such that, for every $0<\varepsilon<\varepsilon_0$ and every $E\in I_\varepsilon$,
\begin{equation}\label{eq:Sf_Leps}
  \operatorname{Sf}(\mathcal L_\varepsilon,E)
=-\operatorname{sgn}(m_{\mathrm{TRB}})
\in\{-1,1\}.  
\end{equation}
Here $m_{\mathrm{TRB}}$ is defined in~\eqref{eq:masses}. Moreover, at $E=\lambda_*$, there is exactly one eigenvalue crossing $E$, occurring near the projected Dirac quasimomentum $k_{\nu_*}$, where
\begin{equation}\label{eq:active-valley}
\nu_*=-\operatorname{sgn}(m_{\mathrm{SPB}}m_{\mathrm{TRB}}).
\end{equation}
\end{theorem}

\begin{figure}[t]
\centering
\includegraphics[width=.92\textwidth]{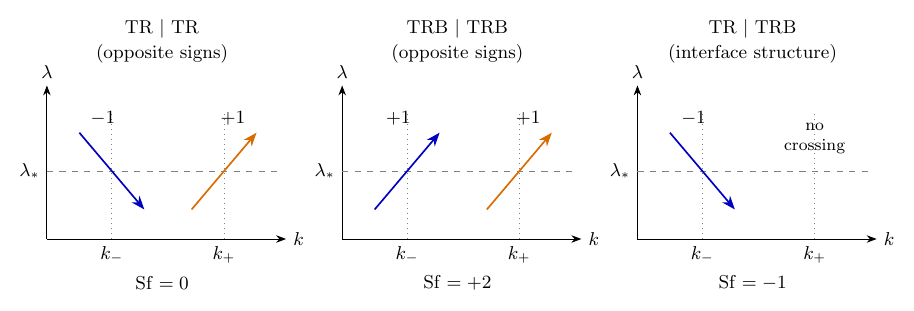}
\caption{Schematic eigenvalue crossings of the reference energy $\lambda_*$ over one period of $k$,
illustrated for $m_{\mathrm{SPB}}>0$ and $m_{\mathrm{TRB}}>0$.
Left: $\bA^{\mathrm{SPB}}(\eps a)$ on the left and $\bA^{\mathrm{SPB}}(-\eps a)$ on the right, with spectral flow $0$.
Middle: $\bA^{\mathrm{TRB}}(\eps b)$ on the left and $\bA^{\mathrm{TRB}}(-\eps b)$ on the right, with spectral flow $+2$.
Right: the interface structure with the SPB medium on the left and the
TRB medium on the right; there is one downward crossing near $k_-$ and
none near $k_+$, giving total spectral flow $-1$. See Theorem~\ref{thm:flow} and Remark~\ref{rem:other-assignments}.
The crossings are drawn at $k_\pm$ for clarity; for the interface structure the crossing occurs at $k_-+o(\eps)$.
}
\label{fig:flow}
\end{figure}

\begin{remark}\label{rem:other-assignments}
The same approach applies to other combinations of the two symmetry-breaking perturbations, provided the corresponding bulk hypotheses and nonzero-splitting conditions hold. The resulting spectral flows are summarized in the following table.
\begin{equation}\label{eq:three-cases}
\begin{array}{c|c|c}
 \text{left medium}&\text{right medium}&\text{spectral flow at }E\\ \hline
 \bA^{\mathrm{SPB}}(\eps a)&\bA^{\mathrm{TRB}}(\eps b)&-\sgn(m_{\mathrm{TRB}})\\
 \bA^{\mathrm{TRB}}(\eps b)&\bA^{\mathrm{SPB}}(\eps a)&\sgn(m_{\mathrm{TRB}})\\
 \bA^{\mathrm{SPB}}(\eps a)&\bA^{\mathrm{SPB}}(-\eps a)&0\\
 \bA^{\mathrm{TRB}}(\eps b)&\bA^{\mathrm{TRB}}(-\eps b)&2\sgn(m_{\mathrm{TRB}})
\end{array}
\end{equation}
In each case, the reference energy $E$ lies in the common bulk gap of the two media. Interchanging the left and right media reverses the sign of the spectral flow. 
Figure~\ref{fig:flow} illustrates the eigenvalue crossings for the case $m_{\mathrm{SPB}}>0$ and $m_{\mathrm{TRB}}>0$.
\end{remark}

The homotopy invariance of spectral flow implies Theorems~\ref{thm:fixed} and~\ref{thm:deform}. Theorem~\ref{thm:fixed} allows modifications close to the interface, and Theorem~\ref{thm:deform} allows the two bulk media and the reference energy to be deformed as well, as long as a common bulk gap around the reference energy stays open. The proofs are included in Section~\ref{sec:stability} for completeness.

\begin{theorem}[Stability with fixed bulks]\label{thm:fixed}
Fix $\eps$ as in Theorem~\ref{thm:flow}. Let $\widehat \bA$ be a bounded
measurable Hermitian tensor, periodic under $\bx\mapsto\bx+\be_2$,
and uniformly positive definite. Suppose that, for some $R>0$,
\[
 \widehat \bA(\bx)=\bA^{\mathrm{SPB}}(\eps a)(\bx)\quad(s_1<-R),\qquad
 \widehat \bA(\bx)=\bA^{\mathrm{TRB}}(\eps b)(\bx)\quad(s_1>R).
\]
Let $\widehat{\mathcal L}(k)$ denote the corresponding family of interface Bloch operators. Then
\begin{equation}\label{eq:fixed-flow}
 \Sf(\widehat \cL,E)=\Sf(\cL_\eps,E),\qquad E\in I_\eps.
\end{equation}
In particular, every $E\in I_\eps$ is an eigenvalue of $\widehat \cL(k)$ for at least one $k\in\R/(2\pi\Z)$, and belongs to the spectrum of the full interface operator $-\nabla\cdot\widehat\bA\nabla$ on $L^2(\R^2)$.
\end{theorem}
\nopagebreak[4]

\begin{theorem}[Stability under deformations of the bulk media]\label{thm:deform}
Fix $\eps$ as in Theorem~\ref{thm:flow}. Let $\vartheta\mapsto\bA^{(\vartheta)}$, $\vartheta\in[0,1]$, be a family of Hermitian, $\be_2$-periodic tensors that is continuous in $L^\infty(\R^2)$, satisfies common ellipticity bounds, and starts at the interface structure, $\bA^{(0)}=\bA^{\mathrm{int}}_\eps$. Suppose that, for some $R>0$ independent of $\vartheta$,
\[
 \bA^{(\vartheta)}=\bA^{(\vartheta)}_{-}\quad(s_1<-R),\qquad
 \bA^{(\vartheta)}=\bA^{(\vartheta)}_{+}\quad(s_1>R),
\]
where $\bA^{(\vartheta)}_{-}$ and $\bA^{(\vartheta)}_{+}$ are $\Lambda$-periodic tensors, and denote by $\cL^{(\vartheta)}_{\pm}=-\nabla\cdot\bA^{(\vartheta)}_{\pm}\nabla$ the corresponding periodic operators on $L^2(\R^2)$. Let $E:[0,1]\to\R$ be continuous with $E(0)\in I_\eps$, and suppose there is $\delta>0$ such that
\begin{equation}\label{eq:deform-gap}
 \dist\big(E(\vartheta),\sigma(\cL^{(\vartheta)}_{-})
              \cup\sigma(\cL^{(\vartheta)}_{+})\big)
 \geq\delta,\qquad 0\leq \vartheta\leq1.
\end{equation}
Then the interface Bloch operators $\cL_{\bA^{(\vartheta)}}(k)$ satisfy
\begin{equation}\label{eq:deform-flow}
 \Sf(\cL_{\bA^{(\vartheta)}},E(\vartheta))=-\sgn(m_{\mathrm{TRB}}),\qquad 0\leq\vartheta\leq1.
\end{equation}
In particular, for every $\vartheta\in[0,1]$, $E(\vartheta)$ is an eigenvalue of $\cL_{\bA^{(\vartheta)}}(k)$ for at least one $k\in\R/(2\pi\Z)$, and belongs to the spectrum of the operator $-\nabla\cdot\bA^{(\vartheta)}\nabla$ on $L^2(\R^2)$.
\end{theorem}

\begin{remark}
It is obvious that the number of edge modes, counted with multiplicity, is bounded below by the spectral flow. Thus a nonzero spectral flow implies that interface modes cannot be eliminated by perturbations that preserve the common bulk gap and the periodicity along the interface. Note that a zero spectral flow does not exclude persistent edge states~\cite{flw2016,li2024,li2026}. 

Defects that destroy the periodicity along the interface, and deformations that close the common bulk gap, are outside the scope of these results.
\end{remark}
Here is a list of the main notations for the reader's convenience. 

\begin{longtable}{p{.27\textwidth}p{.67\textwidth}}
$\eps$ & common perturbation scale \eqref{eq:eps}\\
$\lambda_*$ & Dirac energy \eqref{eq:Dirac}\\
$K_\nu$, $k_\nu$ & Dirac quasimomenta and projected Dirac quasimomenta \eqref{eq:valleys}\\
$k$ & parallel quasimomentum\\
$\nu m_{\mathrm{SPB}}=\nu t_1 a$, $m_{\mathrm{TRB}}=t_2 b$ & effective masses at $K_\nu$ of the SPB and TRB media \eqref{eq:masses} and \eqref{eq:rotation-matrix}\\
$M_*$ & minimum of the two mass magnitudes above \eqref{eq:gap}\\
$I_\eps$ & common bulk gap defined in \eqref{eq:gap}\\
$\cL^{\mathrm{SPB}}_\eps(\bp)$, $\cL^{\mathrm{TRB}}_\eps(\bp)$ & bulk Bloch operators of the two perturbed media below \eqref{eq:twoBulk}\\
$\cL_{\bA}(k)$, $\cL_\eps(k)$ & interface Bloch operator for a tensor $\bA$ below \eqref{eq:form}, and for the interface structure \eqref{eq:interface_Bloch_opt}\\
$s_i(\bx)$& the coordinates of $\bx$ in the basis $\be_i$ \eqref{eq:xine} \\
$h$, $\zeta$ & rescaled energy and quasimomentum along the interface: $z=\lambda_*+\eps h$, $k=k_\nu+\eps\zeta$ \eqref{eq:scaling}\\
$\X_k=H_k^{1/2}(\Gamma)\times H_k^{-1/2}(\Gamma)$ & A product of Sobolev spaces on the interface $\Gamma$ with quasimomentum~$k$ \eqref{eq:X_k}\\
$\X = \X_{k_\nu}$ &The space $\X_k$ when $k=k_\nu$ Section~\ref{sec:flux-basis}\\
$\vec v_i$, $c_i$ & The Cauchy data of the flux basis \eqref{eq:flux-bases} and the functionals \eqref{eq:fluxmaps} \\
$\X=X\oplus Y$ & The decomposition of the space along the flux basis \eqref{eq:projXY}\\

$\mathcal P_X$ & projection from $\X$ onto $X$ along $Y$\\
$\mathcal P,\mathcal Q,\mathcal O$ & finite-rank operators defined in~\eqref{eq:original-finite-rank}, which becomes the matrices in \eqref{eq:finite-rank-matrices} under the flux basis\\
$\mathcal T_0$ & principal-value boundary operator at $(\lambda_*,k_\nu)$ for the unperturbed medium \eqref{eq:T0}\\
$\mathcal M(\mu)$& The multiplication operator by $e^{\ii\mu s_2(\bx)}$ Remark~\ref{lem:conj}
\end{longtable}

\section{Interface Bloch operators and absence of crossings away from $k_\pm$}
\label{sec:fibers}

In this section, we state the definitions and known results on the spectrum and properties of $\cL_{\bA_\eps}$. 
One conclusion from these facts is that $\cL_\eps(k)$ does not cross $\lambda_*$ away from $k_\nu$ as stated in Lemma~\ref{lem:far}.

\begin{lemma}[Norm-resolvent continuity]\label{lem:continuity}
Let $\mathbf A$ vary over a class of tensors satisfying the uniform bounds in \eqref{eq:ellipticity} and let $k$ belong to a compact interval. Then the map $(\bA,k)\mapsto \cL_{\bA}(k)$ is
norm-resolvent continuous with respect to the $L^\infty$ norm on
tensors and the usual topology on $k$. Moreover, the fixed unitary
\[
 (\mathcal Wu)(\bx)=e^{-2\pi\ii s_2}u(\bx)
\]
satisfies
\begin{equation}\label{eq:bloch-gluing}
 \cL_{\bA}(k+2\pi)=\mathcal W \cL_{\bA}(k)\mathcal W^*.
\end{equation}
\end{lemma}
\begin{proof}
The forms \eqref{eq:form} are uniformly coercive on $\V$ up to a common shift, and
\[
 |q_{\bA,k}[u,w]-q_{\bA',k'}[u,w]|
 \leq C(\norm{\bA-\bA'}_\infty+|k-k'|)
          \norm{u}_{H^1}\norm{w}_{H^1}
\]
for any two tensors $\bA,\bA'$ in the class. Norm-resolvent continuity follows from the resolvent identity.
Since $\nabla s_2=\bbeta_2$, the multiplier $\mathcal W$ preserves $\V$ and satisfies $q_{\bA,k+2\pi}[\mathcal Wu,\mathcal Ww]=q_{\bA,k}[u,w]$, which gives \eqref{eq:bloch-gluing}.
\end{proof}


The next lemma on the essential spectra follows from Weyl's singular sequences.
\begin{lemma}[Essential spectrum {\cite[XIII.4]{reed1980methods}}]\label{lem:essential}
Suppose that, for some $R>0$,
$\bA=\bA_{-}$ for $s_1<-R$ and $\bA=\bA_{+}$
for $s_1>R$, where the two bulk tensors $\bA_\pm$ are $\Lambda$-periodic.
Assume all three tensors are bounded, Hermitian, and uniformly elliptic,
and $\bA$ is $\be_2$-periodic. Then
\begin{equation}\label{eq:essential}
 \sigma_\ess(\cL_{\bA}(k))=
 \sigma(\cL_{\bA_{-}}(k))\cup\sigma(\cL_{\bA_{+}}(k)).
\end{equation}
\end{lemma}

\begin{proposition}[Exponential localization \cite{figotin1997localized}]\label{prop:localization}
Under the assumptions of Lemma~\ref{lem:essential}, let $E$ lie outside
both bulk strip spectra. If $\cL_{\bA}(k)u=Eu$, $u\in\mathcal D(\cL_{\bA}(k))$,
then there are $\alpha>0$ and $C_E>0$ such that
\begin{equation}\label{eq:decay}
 e^{\alpha|s_1|}u\in H^1_\per(\Omega),\qquad
 \|e^{\alpha|s_1|}u\|_{H^1}\leq C_E\|u\|_{L^2}.
\end{equation}
\end{proposition}
\begin{proof}
This follows from the Combes--Thomas argument; see \cite{germinet2003}. Let $\chi=\chi(s_1)$ be a smooth cutoff supported
in one of the two half-strips $\{\bx\in\Omega:\pm s_1>R\}$ and equal to $1$ for $\pm s_1\geq R+1$, and let $\bA'\in\{\bA_{-},\bA_{+}\}$ be the bulk tensor with which $\bA$ coincides on that half-strip. Then
$(\cL_{\bA'}(k)-E)(\chi u)=[\cL_{\bA'}(k),\chi]u$ is supported in a bounded strip, and conjugating
$\cL_{\bA'}(k)-E$ with the weight $e^{\alpha|s_1|}$ changes it by $O(\alpha)$ in the operator norm from $\V$ to $\V^*$.
Since $E$ lies outside the bulk strip spectrum, a Neumann series for small $\alpha>0$ bounds
$e^{\alpha|s_1|}\chi u$ in $H^1$ by $C\|u\|_{H^1}\leq C_E\|u\|_{L^2}$. The same argument applies in the other half-strip.
\end{proof}

We show that, for sufficiently small $\varepsilon$, the Dirac energy $\lambda_*$ can belong to the spectrum of $\mathcal L_\varepsilon(k)$ only when $k$ lies near one of the two projected Dirac quasimomenta $k_\pm$. The key ingredient is a resolvent estimate for the unperturbed operator.

\begin{lemma}\label{lem:bulk-gap}
Define
\[
 d_{\mathrm V}(k)=\min_{\nu=\pm1}\dist_{\T}(k,k_\nu),\qquad
 \T=\R/(2\pi\Z).
\]
For $d_{\mathrm V}(k)>0$, $\cL_0(k)-\lambda_*$ is invertible and its inverse satisfies
\begin{equation}\label{eq:far-resolvent}
 \norm{(\cL_0(k)-\lambda_*)^{-1}}_{\V^*\to\V}
 \leq\frac{C}{\min\{d_{\mathrm V}(k),1\}}.
\end{equation}
\end{lemma}
\begin{proof}
For each $\bp$, let $\lambda_j(\bp)$, $j\geq1$, be the eigenvalues of $\cL_0(\bp)$ and let $u_j(\cdot;\bp)$ be corresponding $L^2(\cC)$-orthonormal eigenfunctions. On $\V=H^1_\per(\cC)$ we use the energy norm
\[
 \|u\|_{\bp}^2:=\langle u,(\cL_0(\bp)+1)u\rangle_{\cC}
 =\sum_{j}(1+\lambda_j(\bp))\,|\langle u_j(\cdot;\bp),u\rangle_{\cC}|^2,
\]
which is equivalent to the standard $H^1$ norm, uniformly in $\bp$. On the dual space $\V^*=H^{-1}_\per(\cC)$, we use the dual norm $\|f\|_{\V^*}^2=\sum_j(1+\lambda_j(\bp))^{-1}|\langle u_j(\cdot;\bp),f\rangle_{\cC}|^2$. Since
\[
 (\cL_0(\bp)-\lambda_*)^{-1}f=\sum_j\frac{\langle u_j(\cdot;\bp),f\rangle_{\cC}}{\lambda_j(\bp)-\lambda_*}\,u_j(\cdot;\bp),
\]
the norm of $(\cL_0(\bp)-\lambda_*)^{-1}:\V^*\to\V$ equals $\sup_j(1+\lambda_j(\bp))/|\lambda_j(\bp)-\lambda_*|$. Thus by \eqref{eq:strip-spectrum},
\[
 \norm{(\cL_0(k)-\lambda_*)^{-1}}_{\V^*\to\V}
 \leq C\sup_{\bp=K_\nu+\ell\bbeta_1+\mu_0\bbeta_2,\mu_0=k-k_\nu}\sup_j\frac{1+\lambda_j(\bp)}{|\lambda_j(\bp)-\lambda_*|}.
\]
It therefore suffices to bound the distance between $\lambda_*$ and the Bloch eigenvalues from below.

Close to $k_\nu$, by Lemma~\ref{lem:dispersion} with $\eps=0$, we have that when $\mu:=k-k_\nu\in(-1,1)$ for some $\nu$, the distance from $\lambda_*$ to $\lambda_j(k)$ is bounded below by $\tfrac12c_0d_{\mathrm V}(k)$.
Outside of the above region, the global no-fold condition \eqref{eq:global-isolation} provides a constant lower bound on this distance. Thus the lemma is proved.

\end{proof}

\begin{lemma}[Absence of crossings away from the projected Dirac quasimomenta]\label{lem:far}
There exists a constant $C_{\mathrm V}>0$, such that when $\eps$ is sufficiently small,
\begin{equation}\label{eq:far}
 d_{\mathrm V}(k)\geq C_{\mathrm V}\eps
 \quad\Longrightarrow\quad
 \lambda_*\notin\sigma(\cL_\eps(k)).
\end{equation}
\end{lemma}

\begin{proof}
The difference $\cL_\eps(k)-\cL_0(k)$, defined through the corresponding quadratic forms, is a bounded operator from $\V$ to $\V^*$ satisfying
\[
\|\cL_\eps(k)-\cL_0(k)\|_{\V\to\V^*}\leq C\eps.
\]
Combining this estimate with the resolvent bound \eqref{eq:far-resolvent}, we obtain
\[
\bigl\|
(\cL_\eps(k)-\cL_0(k))
(\cL_0(k)-\lambda_*)^{-1}
\bigr\|_{\V^*\to\V^*}
\leq
\frac{C\eps}{\min\{d_{\mathrm V}(k),1\}}.
\]
Choosing $C_{\mathrm V}$ sufficiently large, the right-hand side is less than $1/2$ whenever
$d_{\mathrm V}(k)\geq C_{\mathrm V}\eps$ and $\eps$ is sufficiently small.
A Neumann-series argument then shows that
$\cL_\eps(k)-\lambda_*:\V\to\V^*$ is invertible.
Consequently, $\lambda_*$ belongs to the resolvent set of $\cL_\eps(k)$ on $\mathcal H$. 
\end{proof}

\section{Boundary operators near $k_\pm$}\label{sec:boundary}
In this section, we investigate edge states close to the Dirac points by  characterizing edge states in terms of boundary integral operators and investigating their limits when the perturbations are weak. These results resemble those in~\cite{li2024}, with
an updated proof of the convergence in the language of resolvents presented in \ref{app:uniform}. 
They serve as a preparation of the new scalar criterion for edge states presented in Section~\ref{sec:count}.

\subsection{Characterization of interface modes by layer potentials}
Fix a $\nu$, consider the interface structure \eqref{eq:interface} at the Dirac quasimomentum $K_\nu$ with its projection $k_\nu$ defined in \eqref{eq:valleys}. Recall that $\Gamma$ is one period of the interface and that $\bn$ is its unit normal pointing to the right (in the direction of increasing $s_1$). Write $\mu=k-k_\nu$ and introduce the boundary-data space
\begin{equation}\label{eq:X_k}
\X_k=H_k^{1/2}(\Gamma)\times H_k^{-1/2}(\Gamma),    
\end{equation}
where $H^{\pm1/2}_k(\Gamma)$ denote the Sobolev spaces of $e^{\ii k}$-quasiperiodic data on $\Gamma$.  

We begin by defining the layer-potential operators associated within each of the periodic media. From now up to \eqref{eq:boundary-matrix}, $\mathbf A_\varepsilon$ represents $\mathbf A^{\mathrm{SPB}}(\varepsilon a)$  or $\mathbf A^{\mathrm{TRB}}(\varepsilon b)$. We will bring the superscripts back after \eqref{eq:boundary-matrix}.
Note that $\mathbf A_\varepsilon$ represents a periodic medium, and not the interface structure $\bA^{\mathrm{int}}_\eps$ defined in \eqref{eq:interface}.

Let
$\mathcal B_\varepsilon u=\mathbf n\cdot\mathbf A_\varepsilon\nabla u$
denote the weak conormal derivative, with the same normal direction $\bn$ used on both sides of the interface.
For $z$ in the resolvent set of $\cL_{\bA_\eps}(k)$, let
$\widetilde G_\eps(\bx,\by;z,k)$ be the integral kernel of the resolvent $(\cL_{\bA_\eps}(k)-z)^{-1}$ on periodic functions.
Then
the integral kernel of $(\cL_{\bA_\eps}-z)^{-1}$ restricted on $e^{\ii k}$-quadsiperiodic functions along $\Gamma$ is 
\begin{equation}
 G_\eps(\bx,\by;z,k)
 =e^{\ii k(s_2(\bx)-s_2(\by))}
       \widetilde G_\eps(\bx,\by;z,k),
 \qquad \text{where}\;s_2(\bx)=\bbeta_2\cdot\bx.  
\end{equation}
We also have the relation
\begin{equation}\label{eq:Gint}
(\cL_{\bA_\eps}(k)-z)^{-1}= \int_{|\ell|<\pi} (\cL_{\bA_\eps}(\bp(\ell))-z)^{-1} \,d\ell,\qquad \text{where}\; \bp= k+ \ell\bbeta_1.
\end{equation}

We introduce the single and double layer functions that are $e^{\ii k}$-quasiperiodic along the interface:
\begin{equation}\label{eq:layers}
\begin{split}
 \cS_\eps(z,k)\phi(\bx)&=\int_\Gamma
      G_\eps(\bx,\by;z,k)\phi(\by)\dd s_\by,\\
 \cD_\eps(z,k)\psi(\bx)&=\int_\Gamma
 \bn\cdot \bA_\eps(\by)^T\nabla_\by G_\eps(\bx,\by;z,k)
       \psi(\by)\dd s_\by.
\end{split}
\end{equation}
The superscript $T$ represents the transpose of a matrix. 
For general trace data, these expressions are understood in the weak sense.

Let $\gamma_\pm$ and $\cB_{\varepsilon,\pm}$ denote the traces and conormal derivatives $\mathbf n\cdot\mathbf A_\varepsilon\nabla u$ taken from $s_1>0$ and $s_1<0$, respectively. Define
\begin{equation}\label{eq:boundary-definitions}
 \begin{aligned}
 \cS_\eps(z,k)\phi
   &=\gamma_+\cS_\eps(z,k)\phi=\gamma_-\cS_\eps(z,k)\phi,\\
 \mathcal K_\eps(z,k)\psi
   &=\tfrac12(\gamma_+\cD_\eps(z,k)\psi+\gamma_-\cD_\eps(z,k)\psi),\\
 \mathcal K_\eps^*(z,k)\phi
   &=\tfrac12(\mathcal B_{\eps,+}\cS_\eps(z,k)\phi
                         +\mathcal B_{\eps,-}\cS_\eps(z,k)\phi),\\
 \mathcal N_\eps(z,k)\psi
   &=\mathcal B_{\eps,+}\cD_\eps(z,k)\psi=\mathcal B_{\eps,-}\cD_\eps(z,k)\psi.
 \end{aligned}
\end{equation}
The symbol $\cS_\eps$ is used both for the single-layer potential and for its trace on $\Gamma$.
These operators are bounded between the corresponding trace spaces:
\[
 \begin{aligned}
 \cS_\eps(z,k) &:H^{-1/2}_k(\Gamma)\longrightarrow H^{1/2}_k(\Gamma),&
 \mathcal K_\eps(z,k) &:H^{1/2}_k(\Gamma)\longrightarrow H^{1/2}_k(\Gamma),\\
 \mathcal K_\eps^*(z,k) &:H^{-1/2}_k(\Gamma)\longrightarrow H^{-1/2}_k(\Gamma),&
 \mathcal N_\eps(z,k) &:H^{1/2}_k(\Gamma)\longrightarrow H^{-1/2}_k(\Gamma).
 \end{aligned}
\]

The layer potentials satisfy the jump relations
\begin{equation}\label{eq:jumps}
\begin{aligned}
 \gamma_\pm\cS_\eps(z,k)&=\cS_\eps(z,k),
 &\gamma_\pm\cD_\eps(z,k)&=\pm\tfrac12 \mathcal I+\mathcal K_\eps(z,k),\\
 \mathcal B_{\eps,\pm}\cS_\eps(z,k)&=\mp\tfrac12 \mathcal I+\mathcal K_\eps^*(z,k),
 &\mathcal B_{\eps,\pm}\cD_\eps(z,k)&=\mathcal N_\eps(z,k).
\end{aligned}
\end{equation}
Define
\begin{equation}\label{eq:boundary-matrix}
 \mathcal T_\eps(z,k) :=
 \begin{pmatrix}-\mathcal K_\eps(z,k)&\cS_\eps(z,k)\\
                -\mathcal N_\eps(z,k)&\mathcal K_\eps^*(z,k)\end{pmatrix}.
\end{equation}

In the media corresponding to $\mathbf A^{\mathrm{SPB}}(\varepsilon a)$ and $\mathbf A^{\mathrm{TRB}}(\varepsilon b)$, we denote the matrix \eqref{eq:boundary-matrix} by 
$\mathcal T_{\mathrm{SPB}}^\eps(z,k)$ and $T_{\mathrm{TRB}}^\eps(z,k)$ respectively.

In \cite{li2026}, using that edge modes decay away from the interface $\Gamma$, we wrote the edge mode in the left (right) medium in layer potentials involving its Cauchy data on $\Gamma$. The matching conditions of $\Gamma$ produces the following characterization of the edge modes.
\begin{lemma}[Layer-potential characterization {\cite[Lemma~25]{li2026}}]\label{lem:physical}
Define the following operators for each quasimomentum $k$ spectral parameter $z$:
\begin{equation}\label{eq:original-combinations}
 \mathcal T_s^\eps(z,k)=\mathcal T_{\mathrm{TRB}}^\eps(z,k)+\mathcal T_{\mathrm{SPB}}^\eps(z,k),
 \qquad
 \mathcal T_n^\eps(z,k)=\mathcal I+\mathcal T_{\mathrm{TRB}}^\eps(z,k)-\mathcal T_{\mathrm{SPB}}^\eps(z,k).
\end{equation}
Suppose $z$ lies in the resolvent sets of both bulk strip operators.
There is an interface mode at $(z,k)$ if and only if there is a nonzero $g\in\X_k$ satisfying
\begin{equation}\label{eq:physical}
\mathcal T_s^\eps(z,k) g=0, \qquad \mathcal T_n^\eps(z,k) g=0.
\end{equation}
Each such $g$ is the common Cauchy datum of a unique interface mode.
\end{lemma}
We have the following two identities.
\begin{lemma}\label{lem:algebra}
\begin{equation}\label{eq:algebra}
 \mathcal T_s^\eps(z,k)\mathcal T_n^\eps(z,k)
        =(2\mathcal I-\mathcal T_n^\eps(z,k))\mathcal T_s^\eps(z,k),
 \qquad
 (\mathcal T_s^\eps(z,k))^2=\mathcal T_n^\eps(z,k)(2\mathcal I-\mathcal T_n^\eps(z,k)).
\end{equation} 
\end{lemma}
\begin{proof}
These two identities directly follow from the Calder\'on identity~\cite{mclean2000strongly}
$(\mathcal T_{\mathrm{TRB}}^\eps)^2=(\mathcal T_{\mathrm{SPB}}^\eps)^2=\mathcal I/4$..
\end{proof}

\begin{remark}\label{lem:conj}
The operators in Lemma~\ref{lem:physical} can be conjugated to act on a common space $k_\nu$.
Let $k=k_\nu+\mu$. Define
$\mathcal M(\mu)$ to be the multiplication operator by $e^{\ii\mu s_2(\bx)}$, where $s_2(\bx)=\bbeta_2\cdot\bx$. Define the conjugated operators
\[
 \begin{aligned}
 \mathcal T_{\mathrm{SPB},\eps,c}(z,k)
 &=\mathcal M(\mu)^{-1}
   \mathcal T_{\mathrm{SPB}}^\eps(z,k)
   \mathcal M(\mu),\\
 \mathcal T_{\mathrm{TRB},\eps,c}(z,k)
 &=\mathcal M(\mu)^{-1}
   \mathcal T_{\mathrm{TRB}}^\eps(z,k)
   \mathcal M(\mu).
 \end{aligned}
\]
Then Lemma~\ref{lem:physical} holds when the operators on the right hand sides of \eqref{eq:original-combinations} 
are replaced by the corresponding conjugated operators and $\X_k$ is replaced by $\X_{k_\nu}$. Lemma~\ref{lem:algebra} also holds for these conjugated operators.
\end{remark}

\subsection{The flux basis and limiting operators}\label{sec:flux-basis}

To analyze the boundary matching conditions in \eqref{eq:original-combinations} near $k_\nu$, we introduce a basis of the Dirac eigenspace that diagonalizes the energy flux across the interface.
\begin{definition}[Flux basis] The flux basis at $K_\pm$ are defined as follows.
\begin{equation}\label{eq:flux-bases}
 \begin{aligned}
 (v_{1}, v_{2})&:=\frac1{\sqrt2}
  \left(\frac{\overline{\theta_*}}v w_1+w_2,
        \frac{\overline{\theta_*}}v w_1-w_2\right)\quad \text{at }K_+,\\
 (v_{1}, v_{2})&:=\frac1{\sqrt2}
  \left(\frac{\overline{\theta_*}}v w_1'-w_2',
        \frac{\overline{\theta_*}}v w_1'+w_2'\right)\quad \text{at }K_-.
 \end{aligned}
\end{equation}
We will distinguish these two bases by specifying which $K_\nu$ we are working with.
\end{definition}

Consider $K_\nu$ with a fixed $\nu$ and denote $\X=\X_{k_\nu}$. The two basis functions $(v_1,v_2)$ carry fluxes of opposite signs, which provides a natural decomposition of the Cauchy data in $\X$~\cite{FlissJoly2016}, in the sense below. 

Let
$\mathcal B_0u=\bn\cdot \bA_0\nabla u$ be the weak conormal derivative.
Let $\vec v_i=(\gamma v_i,\mathcal B_0v_i)^T\in \X$. For
$f=(\psi,\phi)^T\in\X$, define the bounded linear functionals
\begin{equation}\label{eq:fluxmaps}
 c_i(f)=\int_\Gamma
       (\overline{v_i}\phi-\overline{\mathcal B_0v_i}\psi)\dd s,
 \qquad i=1,2.
\end{equation}

We have the following Lemma.
\begin{lemma}\label{lem:flux}
At either valley, the flux basis satisfies
\begin{equation}\label{eq:flux}
 c_i(\vec v_j)=\ii(-1)^{j-1}v\delta_{ij}.
\end{equation}
\end{lemma}
\begin{proof}
Differentiating the Bloch form on the fixed periodic domain and using Green's identity on the cell, we obtain
\[
 \left\langle e^{-\ii K_\nu\cdot\bx}v_i,
 (\bbeta_1\cdot\nabla_\bp\cL_0)(K_\nu)
                  e^{-\ii K_\nu\cdot\bx}v_j\right\rangle_\cC
 =-\ii\int_\cC\bbeta_1\cdot
       (\overline{v_i}\bA_0\nabla v_j-v_j\bA_0\nabla\overline{v_i})\dd\bx
       =-\ii c_i(\vec v_j).
\]
By \eqref{eq:rotation-matrix}, the matrix of $(\bbeta_1\cdot\nabla_\bp\cL_0)(K_\nu)$ with respect to the $\Lambda$-periodic parts of the rotation basis is
\[
 \nu\begin{pmatrix}0&\overline{\theta_*}\\\theta_*&0\end{pmatrix},
\]
and the coefficient vectors of the two functions in \eqref{eq:flux-bases}
are eigenvectors of this matrix with eigenvalues $v$ and $-v$,
respectively.
\end{proof}

We now introduce three finite-rank operators on the boundary-data space:
\begin{equation}\label{eq:original-finite-rank}
 \mathcal P f=c_1(f)\vec v_1+c_2(f)\vec v_2,\quad
 \mathcal Q f=c_2(f)\vec v_1+c_1(f)\vec v_2,\quad
 \mathcal O f=-c_2(f)\vec v_1+c_1(f)\vec v_2.
\end{equation}
Let $X=\operatorname{span}\{\vec v_1,\vec v_2\}$ and
$Y=\ker c_1\cap\ker c_2$. Then $\X=X\oplus Y$, with the associated 
projections
\begin{equation}\label{eq:projXY}
\mathcal P_X f=\frac{c_1(f)}{\ii v}\vec v_1
             -\frac{c_2(f)}{\ii v}\vec v_2,\quad
\mathcal P_Y f=f - \mathcal P_X f.
\end{equation}
Note $\mathcal P$ in \eqref{eq:original-finite-rank} and $\mathcal P_X$ in \eqref{eq:projXY} are two different operators. The three operators in \eqref{eq:original-finite-rank} in the basis~$(\vec v_1,\vec v_2)$ take the forms
\begin{equation}\label{eq:finite-rank-matrices}
 \mathcal P|_X=\ii v\bsigma_3,\qquad
 \mathcal Q|_X=v\bsigma_2,\qquad
 \mathcal O|_X=\ii v\bsigma_1,\qquad \mathcal P|_Y=\mathcal Q|_Y=\mathcal O|_Y=0.
\end{equation}

For a nonzero real mass $m$, define
\begin{equation}\label{eq:denominator}
\begin{split}
 r(m;h,\zeta)&=\sqrt{m^2+\tfrac34v^2\zeta^2-h^2},\\
 \beta(m;h,\zeta)&=\frac{h}{2v r(m;h,\zeta)},\qquad
 \xi(m;h,\zeta)=\frac{m}{2v r(m;h,\zeta)},\\
 \varsigma(m;h,\zeta)&=\frac{\ii\sqrt3\,\zeta}{4r(m;h,\zeta)},\\
 \mathcal F(m;h,\zeta)&=\beta(m;h,\zeta)\mathcal P
                    +\xi(m;h,\zeta)\mathcal Q
                    +\varsigma(m;h,\zeta)\mathcal O.
\end{split}
\end{equation}
The square root is taken with positive real part. 
Define 
\begin{equation}\label{eq:T0}
\mathcal T_0 = \begin{pmatrix}-\mathcal K_0&\cS_0\\
                -\mathcal N_0&\mathcal K_0^*\end{pmatrix}:= \mathcal T_0(\lambda_*,k_{\nu})
\end{equation}
to be the operator \eqref{eq:boundary-matrix}, where $\bA_\eps$ is replaced by $\bA_0$,  $k=k_\nu$, $z=\lambda_*$, and the integral in \eqref{eq:Gint} is replaced by the principle-value integral $\lim_{\eta\to0^+}\int{\eta<|\ell|<\pi}$.
The principle value is introduced because $\lambda_*$ belongs to the spectrum of $\cL_0(k_\nu)$.

We are now ready to state the limits of the operators in Lemma~\ref{eq:physical}.
\begin{proposition}[Uniform limits of the boundary integral operators]\label{prop:uniform}
The operator $\mathcal T_0$ defined in \eqref{eq:T0} is bounded on~$\X_{k_\nu}$. 
Let \begin{equation}\label{eq:scaling}
 z=\lambda_*+\eps h,\qquad k=k_\nu+\mu,\qquad \mu=\eps\zeta,
 \qquad |\zeta|\leq\eps^{-1/2}.
\end{equation}
For every fixed
$d\in(0,1)$, the two boundary operators admit the expansions
\begin{equation}\label{eq:uniform}
 \begin{aligned}
\mathcal M(\eps\zeta)^{-1}
   \mathcal T_{\mathrm{SPB}}^\eps(\lambda_*+\eps h,k_\nu+\eps\zeta)
   \mathcal M(\eps\zeta)
 &=\mathcal T_0+\mathcal F(\nu m_{\mathrm{SPB}};h,\zeta)
                  +\mathcal R_{\mathrm{SPB},\eps}(h,\zeta),\\
\mathcal M(\eps\zeta)^{-1}
   \mathcal T_{\mathrm{TRB}}^\eps(\lambda_*+\eps h,k_\nu+\eps\zeta)
   \mathcal M(\eps\zeta)
 &=\mathcal T_0+\mathcal F(m_{\mathrm{TRB}};h,\zeta)
                  +\mathcal R_{\mathrm{TRB},\eps}(h,\zeta),
 \end{aligned}
\end{equation}
where the remainders $\mathcal R_{\mathrm{SPB},\eps}(h,\zeta)$ and $\mathcal R_{\mathrm{TRB},\eps}(h,\zeta)$ tend to zero in the operator norm on $\X_{k_\nu}$ as $\eps\to0^+$,
uniformly for
\[
 h\in\C,\quad |h|\leq dM_*,\qquad
 \zeta\in\R,\quad |\zeta|\leq\eps^{-1/2}.
\]
\end{proposition}

The proof of Proposition~\ref{prop:uniform} is given in \ref{app:uniform}.

The next corollary is on properties of $\cT_0$.
\begin{corollary}\label{lem:regular}
The principal-value operator $\cT_0$ defined in \eqref{eq:T0} satisfies
\begin{equation}\label{eq:T0}
 \mathcal T_0\vec v_i=0,\qquad
 c_i(\mathcal T_0f)=0,\qquad
 (\mathcal T_0)^2=\tfrac14(\mathcal I-\mathcal P_X).
\end{equation}
\end{corollary}
\begin{proof}
Consider the spatial-symmetry-breaking medium at the chosen valley, and set
$m=\nu m_{\mathrm{SPB}}\ne0$. Its boundary operator satisfies
$\mathcal T_{\mathrm{SPB},\eps}^2=\mathcal I/4$. Passing to the limit in Proposition~\ref{prop:uniform} gives
\[
 (\mathcal T_0+\mathcal F(m;h,\zeta))^2=\mathcal I/4.
\]
The restrictions of the three finite-rank operators $\mathcal P$, $\mathcal Q$ and $\mathcal O$ in \eqref{eq:finite-rank-matrices} imply that
$\mathcal F(m;h,\zeta)^2=\mathcal P_X/4$. Consequently,
\[
 \mathcal T_0^2+\mathcal T_0\mathcal F+\mathcal F\mathcal T_0
       =(\mathcal I-\mathcal P_X)/4.
\]

Since the expansion is smooth near $(h,\zeta)=(0,0)$, we may differentiate this identity with respect to $h$ and $\zeta$.  At the origin, a direct computation leads to
\[
 \partial_h\mathcal F=\frac{\mathcal P}{2v|m|},\qquad
 \partial_h^2\mathcal F=\frac{m\mathcal Q}{2v|m|^3},\qquad
 \partial_\zeta\mathcal F=\frac{\ii\sqrt3\,\mathcal O}{4|m|}.
\]
Thus $\mathcal T_0$ anticommutes with $\mathcal P$, $\mathcal Q$, and $\mathcal O$.
Each of these maps is zero on $Y$ and invertible on $X$. The
anticommutation therefore forces both off-diagonal blocks of
$\mathcal T_0$ relative to $X\oplus Y$ to vanish. 
Moreover, the restriction of $\cT_0$ to $X$
anticommutes with all three Pauli matrices and hence is zero.
It follows that $\mathcal T_0\mathcal F=\mathcal F\mathcal T_0=0$,
and therefore, $\mathcal T_0^2=(\mathcal I-\mathcal P_X)/4$. The other two identities in
\eqref{eq:T0} follow from the same block decomposition.
\end{proof}

\section{Eigenvalue crossing close to $k_\pm$ and Proof of Theorem~\ref{thm:flow}}
\label{sec:count}
In this section, we focus on crossings close to $k_\pm$, by deriving a new scalar criterion for the existence of edge modes near the Dirac points. Using this scalar criterion, we will complete the crossing counts and prove Theorem~\ref{thm:flow}.

We consider the interface
structure \eqref{eq:interface} and its interface Bloch operators $\mathcal L_\varepsilon(k)$ defined in \eqref{eq:interface_Bloch_opt}, and assume that $\eps>0$ is sufficiently small. 
By \eqref{eq:masses}, the effective masses $\nu m_{\mathrm{SPB}}$ and $m_{\mathrm{TRB}}$ of the left and right media at $K_\nu$
have the same sign at one valley and have opposite signs at the other valley. We will use $\nu_*$ to represent the label of the valley where $\nu m_{\mathrm{SPB}}$ and $m_{\mathrm{TRB}}$ have opposite signs, and call $k_{\nu_*}$ the contributing valley, and $k_{-\nu_*}$ the noncontributing valley. Note that this definition of $\nu_*$ coincides with \eqref{eq:active-valley}. We also denote $s_*:=\sgn(m_{\mathrm{TRB}})$.

\subsection{The contributing valley}
We first consider the contributing valley $k_{\nu_*}$. From \eqref{eq:original-combinations}, for $|\zeta|\leq\eps^{-1/2}$, when $\eps\to0^+$, 
\begin{equation}\label{eq:limitsn}
\begin{aligned}
T_{s,c}^\eps(h,\zeta):= \mathcal M(\eps\zeta)^{-1}\mathcal T_s^\eps(\lambda_*+\eps h,k_{\nu_*} + \eps \zeta) \mathcal M(\eps\zeta)&\to 2\mathcal T_0 + \mathcal U_s(h,\zeta),\\ 
T_{n,c}^\eps(h,\zeta):= \mathcal M(\eps\zeta)^{-1}\mathcal T_n^\eps(\lambda_*+\eps h,k_{\nu_*} + \eps \zeta) \mathcal M(\eps\zeta) &\to \mathcal I+\mathcal U_n(h,\zeta),
\end{aligned}
\end{equation} 
where at each $(h,\zeta)$,
\begin{equation}
\begin{aligned}
\mathcal U_s &=2\mathcal T_0+
 (\beta(m_{\mathrm{TRB}})+\beta(m_{\mathrm{SPB}}))\mathcal P+
 (\xi(m_{\mathrm{TRB}})+\xi(\nu_*m_{\mathrm{SPB}}))\mathcal Q+
 (\varsigma(m_{\mathrm{TRB}})+\varsigma(m_{\mathrm{SPB}}))\mathcal O\,\\
\mathcal U_n&=\mathcal I + (\beta(m_{\mathrm{TRB}})-\beta(m_{\mathrm{SPB}}))\mathcal P+
 (\xi(m_{\mathrm{TRB}})-\xi(\nu_*m_{\mathrm{SPB}}))\mathcal Q+
 (\varsigma(m_{\mathrm{TRB}})-\varsigma(m_{\mathrm{SPB}}))\mathcal O.
\end{aligned}
\end{equation}
Note that only the mass parameter of $\xi$ has $\nu_*$, since $\beta$ and $\varsigma$ do not depend on the sign of the mass parameter.
We will use the structure of $\mathcal U_n(0,0)$, which can be derived easily, or be looked up in ~\cite{li2024,li2026},  to derive a scalar criterion that is equivalent to \eqref{eq:physical}. 
Define the vectors in $\X=\X_{\nu_*}$:
\[
 u_-=\frac{\vec v_1-\ii s_*\vec v_2}{\sqrt2},\qquad
 u_+=\frac{\ii\vec v_1-s_*\vec v_2}{\sqrt2}.
\]
When $h=\zeta=0$,
\[
 \mathcal U_n(0,0)u_-=0,\qquad
 \mathcal U_n(0,0)u_+=2u_+,\qquad
 \mathcal U_n(0,0)|_Y=\mathcal I.
\]
We have the decomposition
$\X=\C u_-\oplus\C u_+\oplus Y$ and the corresponding projection $f=\ell_-(f)u_-+\ell_+(f)u_++(\mathcal I-\mathcal P_X)f$, where
\[
 \ell_-(f)=\frac{-\ii c_1(f)-s_* c_2(f)}{\sqrt2v},\qquad
 \ell_+(f)=\frac{-c_1(f)-\ii s_* c_2(f)}{\sqrt2v}.
\]
Here we have used
$\ell_-(u_-)=\ell_+(u_+)=1$,
$\ell_-(u_+)=\ell_+(u_-)=0$, and both functionals vanish on $Y$, which follow from  \eqref{eq:flux}.
Set $\mathcal Q_\pm f=f-\ell_\pm(f)u_\pm$. These projections are bounded
and independent of $h,\zeta,\eps$. 
The operator
\[
 \mathcal Q_-\mathcal T^\eps_{n,c}|_{\ker\ell_-}:
 \C u_+\oplus Y \longrightarrow \C u_+\oplus Y
\]
is invertible when $h$, $\zeta$ and $\eps$ are sufficiently small,
since at $h=\zeta=0$, $\lim_{\eps\to0^+}\mathcal T^\eps_{n,c}(0,0)=\mathcal U_n(0,0)$ is multiplication by $2$ on
$\C u_+$ and by $\mathcal I$ on $Y$. 

\begin{lemma}[A scalar criterion]\label{lem:scalar}
Consider the Bloch operators $\cL_\eps(k)$ under
Assumptions~\ref{ass:bulk}--\ref{ass:mass}. Let~$\nu_*$ be given by~\eqref{eq:active-valley}, so that the two masses at $K_{\nu_*}$
have opposite signs, and denote $s_*=\sgn(m_{\mathrm{TRB}})$. 
There are $r_k,r_E>0$ such that,
for real $|\zeta|\leq r_k$, $|h|\leq r_E$ and sufficiently small $\eps>0$,
there exists an $f_\eps\neq0$ that satisfies 
\begin{equation}\label{eq:simul_f}
\mathcal T^\eps_{n,c} f_\eps=\mathcal T^\eps_{s,c} f_\eps=0,
\end{equation}
if and only if 
\begin{equation}\label{eq:analytic-scalar}
g_\eps(h,\zeta):=\ell_+\bigg(\mathcal T^\eps_{s,c}\Big(\mathcal I -\bigl(\mathcal Q_-\mathcal T^\eps_{n,c}|_{\ker\ell_-}\bigr)^{-1}\mathcal Q_-\mathcal T^\eps_{n,c}\Big)u_-\bigg)=0.
\end{equation}
When \eqref{eq:analytic-scalar} holds, \eqref{eq:simul_f} has a one dimensional kernel spanned by 
\begin{equation}\label{eq:feps_form}
f_\eps=u_-+w_\eps,\quad \text{where}\; w_\eps=-\bigl(\mathcal Q_-\mathcal T^\eps_{n,c}|_{\ker\ell_-}\bigr)^{-1}\mathcal Q_-\mathcal T^\eps_{n,c}u_-.
\end{equation} 
\begin{proof}
Note since $\ker \lim_{\eps\to0^+}\mathcal T^\eps_{n,c} =\Span\{u_-\}$, $\mathcal Q_-\mathcal T^\eps_{n,c}|_{\C u_+\bigoplus Y}$ is invertible, every $f_\eps\neq0$ satisfying $\mathcal Q_-\mathcal T^\eps_{n,c} f_\eps=0$ has a nonzero component in $\mathbb Cu_-$, thus  takes the form \eqref{eq:feps_form} up to scaling.  

We first show that the condition \eqref{eq:analytic-scalar} is necessary. 
Observe $\mathcal T^\eps_{n,c} f_\eps=0$ implies $\mathcal Q_-\mathcal T^\eps_{n,c} f_\eps=0$, which further implies $f_\eps$ has the form $f_\eps=u_-+w_\eps$ and $w_\eps=-\bigl(\mathcal Q_-\mathcal T^\eps_{n,c}|_{\ker\ell_-}\bigr)^{-1}\mathcal Q_-\mathcal T^\eps_{n,c}u_-$.
Thus $g_\eps(h,\zeta) =\ell_+(\mathcal T^\eps_{s,c} f_\eps)=\ell_+(0)=0$.

We next show \eqref{eq:analytic-scalar} is sufficient. 
That is, we will show that \eqref{eq:analytic-scalar} implies that $f_\eps$ defined in \eqref{eq:feps_form} satisfies $\mathcal T^\eps_{n,c} f_\eps=\mathcal T^\eps_{s,c} f_\eps=0$. 
Since this $f_\eps$  satisfies $\mathcal Q_-\mathcal T^\eps_{n,c} f_\eps=0$, there exists a scalar function $n_\eps$, such that $\mathcal T^\eps_{n,c} f_\eps=n_\eps u_-$. Using $(\mathcal T^\eps_{n,c}-2\mathcal I)\mathcal T^\eps_{s,c}=-\mathcal T^\eps_{s,c} \mathcal T^\eps_{n,c}$, we obtain
\[(\mathcal T^\eps_{n,c}-2\mathcal I)\mathcal T^\eps_{s,c}f_\eps = -\mathcal T^\eps_{s,c} \mathcal T^\eps_{n,c} f_\eps = -n_\eps \mathcal T^\eps_{s,c}u_-.\]
Using $(\mathcal T^\eps_{s,c})^2=\mathcal T^\eps_{n,c}(2\mathcal I-\mathcal T^\eps_{n,c})$, we obtain
\[
 n_\eps\Bigl(2u_--\mathcal T^\eps_{n,c}u_-
 +\mathcal T^\eps_{s,c}
  \bigl(\mathcal Q_+(\mathcal T^\eps_{n,c}-2\mathcal I)|_{\ker\ell_+}\bigr)^{-1}
  \mathcal Q_+\mathcal T^\eps_{s,c}u_-\Bigr)=0.
\]
As the quantity in the parentheses is nonzero for small $\eps$, we obtain $n_\eps=0$, which implies $\mathcal T^\eps_{n,c} f_\eps=\mathcal T^\eps_{s,c} f_\eps=0$.
\end{proof}

\end{lemma}

\begin{proposition}[The dispersion relation at the contributing valley]\label{lem:cont}
Consider the Bloch operators $\cL_\eps(k)$ under
Assumptions~\ref{ass:bulk}--\ref{ass:mass}. Let $\nu_*$ be given by~\eqref{eq:active-valley}, so that the two masses at $K_{\nu_*}$
have opposite signs, and denote $s_*=\sgn(m_{\mathrm{TRB}})$. 
There are $r_k,r_E>0$ such that,
for real $|\zeta|\leq r_k$, $|h|\leq r_E$ and sufficiently small $\eps>0$,
$\cL_\eps(k)$
at $k=k_{\nu_*}+\eps\zeta$ has exactly one eigenvalue in
$|\lambda-\lambda_*|<r_E\eps$. It is simple, real analytic in $k$,
and satisfies
\begin{equation}\label{eq:local-dispersion}
 \lambda_{\nu_*}(\eps,k_{\nu_*}+\eps\zeta)
 =\lambda_*+\eps h_{\nu_*,\eps}(\zeta),\qquad
 h_{\nu_*,\eps}(\zeta)=-s_*\frac{\sqrt3v}{2}\zeta+o(1).
\end{equation}
In addition, the derivative satisfies the following relation uniformly on this interval,
\begin{equation}\label{eq:local-slope}
 h_{\nu_*,\eps}'(\zeta)=
 \partial_k\lambda_{\nu_*}(\eps,k_{\nu_*}+\eps\zeta)
 =-s_*\frac{\sqrt3v}{2}+o(1).
\end{equation}
\end{proposition}
\begin{proof}
We only need to show that the $(h,\zeta)$ pairs solving \eqref{eq:analytic-scalar} satisfy \eqref{eq:local-dispersion} and \eqref{eq:local-slope}. We will first show that the solutions to the limit of \eqref{eq:analytic-scalar} have this property, and then use Rouch\'e's theorem to show that the solutions to the full function \eqref{eq:analytic-scalar} have this property as well.

By \eqref{eq:analytic-scalar},
\[g_\eps(h,\zeta)=\ell_+\bigg(\mathcal T^\eps_{s,c}(h,\zeta)(u_-+w_\eps)\Big),\quad \text{where}\; w_\eps=-\bigl(\mathcal Q_-\mathcal T^\eps_{n,c}(h,\zeta)|_{\ker\ell_-}\bigr)^{-1}\mathcal Q_-\mathcal T^\eps_{n,c}(h,\zeta)u_-.\]
For the limits in \eqref{eq:limitsn}, we have that in the the basis 
$(u_-,u_+)$, 
\begin{equation}\label{eq:local-matching-matrices}
\mathcal U_n|_X=
\begin{pmatrix}1-d_+&-q\Delta\\p\Delta&1+d_+\end{pmatrix},\qquad
\mathcal U_s|_X=
\begin{pmatrix}-d_-&-q\Sigma\\p\Sigma&d_-\end{pmatrix}.
\end{equation}
Here
\[
 \begin{aligned}
 d_+&=\frac12\left(\frac{\rho_{\mathrm{TRB}}}{r_{\mathrm{TRB}}}
                 +\frac{\rho_{\mathrm{SPB}}}{r_{\mathrm{SPB}}}\right),&
 d_-&=\frac12\left(\frac{\rho_{\mathrm{TRB}}}{r_{\mathrm{TRB}}}
                 -\frac{\rho_{\mathrm{SPB}}}{r_{\mathrm{SPB}}}\right),\\
 \Delta&=\frac12\left(\frac1{r_{\mathrm{TRB}}}
                      -\frac1{r_{\mathrm{SPB}}}\right),&
 \Sigma&=\frac12\left(\frac1{r_{\mathrm{TRB}}}
                      +\frac1{r_{\mathrm{SPB}}}\right),
 \end{aligned}
\]
where 
\[
 \rho_{\mathrm{TRB}}=|m_{\mathrm{TRB}}|,\quad
 \rho_{\mathrm{SPB}}=|\nu m_{\mathrm{SPB}}|,\quad
 p=h+s_* \frac{\sqrt3v}{2}\zeta,\quad q=h-s_* \frac{\sqrt3v}{2}\zeta,
\]
and
$r_{\mathrm{SPB}}=\sqrt{\rho_{\mathrm{SPB}}^2-pq}$ and
$r_{\mathrm{TRB}}=\sqrt{\rho_{\mathrm{TRB}}^2-pq}$,
which takes positive values when $h=\zeta=0$.
We also have from Corollary \ref{lem:regular} that $\mathcal T_0|_X=0$ and $\ran \mathcal T_0\subset Y$.
Thus we obtain that as $\eps\to0^+$,
\[\mathcal Q_-\mathcal T^\eps_{n,c}(h,\zeta)u_- \to -q\Delta u_+ \quad\text{and}\; w_\eps\to w_0:= -\frac{p\Delta}{1+d_+}u_+.\]
Consequently, as $\eps\to0^+$,
\begin{equation}\label{eq:scalar-explicit}
 g_\eps(h,\zeta)\to
 g_0(h,\zeta)=\ell_+\bigl(\mathcal U_s(u_-+w_0)\bigr)=\left(h+s_*\frac{\sqrt3v}{2}\zeta\right)b_{\mathrm{red}}(h,\zeta),
\end{equation}
where
\[ b_{\mathrm{red}}(h,\zeta) = \frac{r_{\mathrm{TRB}}+r_{\mathrm{SPB}}+\rho_{\mathrm{TRB}}+\rho_{\mathrm{SPB}}}
 {2r_{\mathrm{TRB}}r_{\mathrm{SPB}}
       +\rho_{\mathrm{TRB}}r_{\mathrm{SPB}}+\rho_{\mathrm{SPB}}r_{\mathrm{TRB}}}.
\]
It is easy to verify that
\[b_{\mathrm{red}}(0,0)
=\partial_hg_0(0,0)
=\alpha:=\tfrac12(\rho_{\mathrm{TRB}}^{-1}+\rho_{\mathrm{SPB}}^{-1})>0.\]

It is well known that there exists a $c_k$, such that $\big(\cL_{\eps}(k_\nu+\eps\zeta)-(\lambda_*+\eps h)\big)^{-1}:\V^*\to\V$ is jointly analytic in $(h,\zeta)\in\mathbb C^2$ satisfying $|h|<dM_*$ and $|\zeta|<c_k$. Moreover, the identities in Lemma~\ref{lem:algebra} and the uniform convergence in Proposition~\ref{prop:uniform} hold for these $(h,\zeta)$. Thus $g_\eps(h,\zeta)$ is also jointly analytic in this region and it converges uniformly to $g_0(h,\zeta)$ defined in \eqref{eq:scalar-explicit}.

Thus there exsits $r_E\in(0,dM_*)$ and $r_k\in(0,c_k)$ satisfying $\sqrt3v r_k<r_E$, such that 
$|b_{\mathrm{red}}(h,\zeta)|\geq\alpha/2$ on the region $D:=\{(h,\zeta)\in\mathbb C^2,|h|<r_E,|\zeta|<r_k\}$.

Then for each fixed $\zeta\in\mathbb C$ with $|\zeta|<r_k$, $|g_\eps(h,\zeta)|$ will be uniformly bounded from below by a positive constant for $|h|=r_E$. Rouch\'e's theorem implies that $g_\eps(\cdot,\zeta)$ has 
exactly one zero in $|h|<r_E$, counted
with multiplicity. These zeros give a holomorphic function
$h_{\nu,\eps}(\zeta)$ for $|\zeta|<r_k$. 
When $\zeta$ is restricted to $\mathbb R$,
$h_{\nu,\eps}(\zeta)$  provides the relation between the energy and the quasimomentum of the edge modes. 

The right hand side of \eqref{eq:scalar-explicit}  give
\[
 h_{\nu,\eps}(\zeta)+s_*\tfrac{\sqrt3v}{2}\zeta=o(1)
\]
uniformly on the complex disk $|\zeta|\leq r_k$.
Cauchy's formula for the derivative then gives a uniform
$o(1)$ derivative error on $|\zeta|\leq r_k$.
This proves \eqref{eq:local-dispersion} and
\eqref{eq:local-slope}.
\end{proof}

\subsection{The noncontributing valley}
We next show that there are no eigenvalue crossings close to the non-contributing valley $k_{-\nu_*}$.
\begin{proposition}[No crossings at $k_{-\nu_*}$]\label{lem:noncont}
Let $\nu_*$ be given by \eqref{eq:active-valley}.
For all sufficiently small $\eps>0$,
$\lambda_*\notin\sigma(\cL_\eps(k))$ whenever
$|k-k_{-\nu_*}|\leq\sqrt\eps$.
\end{proposition}
\begin{proof}
For the noncontributin valley $k_{-\nu_*}$, by Proposition~\ref{prop:uniform}, when $\eps\to0^+$,
\begin{equation}
\begin{aligned}
 \mathcal M(\eps\zeta)^{-1}\mathcal T_n^\eps(\lambda_*+\eps h,k_{-\nu_*} + \eps \zeta) \mathcal M(\eps\zeta) &\to \mathcal I+\mathcal U_{n,-*}(h,\zeta)\quad\text{for}\; |k-k_{-\nu_*}|\leq\sqrt\eps,
\end{aligned}
\end{equation} 
where at each $(h,\zeta)$,
\begin{equation}
\begin{aligned}
\mathcal U_{n,-\nu*}&=(\beta(m_{\mathrm{TRB}})-\beta(m_{\mathrm{SPB}}))\mathcal P+
 (\xi(m_{\mathrm{TRB}})-\xi(-\nu_*m_{\mathrm{SPB}}))\mathcal Q+
 (\varsigma(m_{\mathrm{TRB}})-\varsigma(m_{\mathrm{SPB}}))\mathcal O.
\end{aligned}
\end{equation}
The matrix of $\mathcal I + \mathcal U_{n,-\nu_*}$ under the basis $(\vec v_1,\vec v_2)$ takes the form
\begin{equation}\label{eq:necessary-matrix}
\begin{pmatrix}
 1+\ii v\delta\beta&\ii v(\delta\varsigma-\delta\xi)\\
 \ii v(\delta\varsigma+\delta\xi)&1-\ii v\delta\beta
 \end{pmatrix},
\end{equation}
where $\delta\beta=\beta(m_{\mathrm{TRB}})-\beta(m_{\mathrm{SPB}})$,
$\delta\xi=\xi(m_{\mathrm{TRB}})-\xi(-\nu_*m_{\mathrm{SPB}})$, and
$\delta\varsigma=\varsigma(m_{\mathrm{TRB}})-\varsigma(m_{\mathrm{SPB}})$.
Its determinant takes the form
\begin{equation}\label{eq:necessary-determinant}
\frac12\left(1+
 \frac{m_{\mathrm{TRB}}(-\nu_*m_{\mathrm{SPB}})+\tfrac34v^2\zeta^2-h^2}
      {r_{\mathrm{TRB}}(h,\zeta)r_{\mathrm{SPB}}(h,\zeta)}\right).
\end{equation}
As $m_{\mathrm{TRB}}(-\nu_*m_{\mathrm{SPB}})>0$ and $h=0$ for $z=\lambda_*$, the determinant is never zero, and thus kernel of $\mathcal I + \mathcal U_{n,-\nu_*}$ is trivial. It follows when $\eps$ is sufficiently small, $T_n^\eps(\lambda_*+\eps h,k_{-\nu_*} + \eps \zeta)$ never has a nontrivial kernel for these parameters, excluding $\lambda_*$ as an eigenvalue of $\cL_\eps(k)$ for these $k$'s.
\end{proof}

\subsection{Proof of Theorem~\ref{thm:flow}}

\begin{proof}[Proof of Theorem~\ref{thm:flow}]
By Lemma~\ref{lem:dispersion}, the two periodic bulk media have a common spectral gap~\(I_\varepsilon\). Moreover, Lemmas~\ref{lem:continuity} and~\ref{lem:essential} imply that, for every $E\in I_\eps$, the operators \(\mathcal L_\varepsilon(k)-E\) form a gap-continuous family of self-adjoint Fredholm operators.

For the spectral flow through the reference energy \(\lambda_*\), combining Lemma~\ref{lem:far} and Propositions~\ref{lem:cont} and \ref{lem:noncont}, we obtain, $\operatorname{Sf}(\mathcal L_\varepsilon,\lambda_*) = -\operatorname{sgn}(m_{\mathrm{TRB}})$.

For other reference energies \(E\in I_\varepsilon\), the definition \eqref{eq:sf-def} obviously implies 
\[
\operatorname{Sf}(\mathcal L_\varepsilon,E)=\operatorname{Sf}(\mathcal L_\varepsilon,\lambda_*)=-\operatorname{sgn}(m_{\mathrm{TRB}}).
\]
This proves \eqref{eq:Sf_Leps} and completes the proof.
\end{proof}

\section{Stability under deformations}\label{sec:stability}
In Section~\ref{sec:count}, we found the spectral flow of $\cL_\eps(k)$ for sufficiently small $\eps$. 
The smallness of $\eps$ was used only to compute the spectral flow for the interface structure. We now establish the invariance of the spectral flow under continuous deformations of the coefficients and the reference energy, provided that a common bulk spectral gap remains open, and use it to prove Theorems~\ref{thm:fixed} and~\ref{thm:deform}.

\subsection{Homotopy invariance of the spectral flow}
\begin{theorem}[Homotopy invariance of spectral flow]\label{thm:homotopy}
Let $\vartheta\mapsto \bA^{(\vartheta)}$ be continuous in $L^\infty(\R^2)$ for
$\vartheta\in[0,1]$. Suppose all tensors are Hermitian, $\be_2$-periodic,
and satisfy common ellipticity bounds. Assume, for one fixed $R$,
\[
 \bA^{(\vartheta)}=\bA^{(\vartheta)}_{-}\quad(s_1<-R),\qquad
 \bA^{(\vartheta)}=\bA^{(\vartheta)}_{+}\quad(s_1>R),
\]
where $\bA^{(\vartheta)}_{-}$ and $\bA^{(\vartheta)}_{+}$ are
$\Lambda$-periodic tensors.

Let \(\mathcal L^{(\vartheta)}_{-}\) and \(\mathcal L^{(\vartheta)}_{+}\) be the corresponding full-space periodic operators, and let \(\mathcal L_{\mathbf A^{(\vartheta)}}(k)\) denote the interface Bloch operators defined by the form \eqref{eq:form}. Let $E:[0,1]\to\R$ be continuous
and suppose there is $\delta>0$ such that
\begin{equation}\label{eq:homotopy-gap}
 \dist\big(E(\vartheta),\sigma(\cL^{(\vartheta)}_{-})
              \cup\sigma(\cL^{(\vartheta)}_{+})\big)
 \geq\delta,\qquad 0\leq \vartheta\leq1.
\end{equation}
Then the spectral flow of $k\mapsto \cL_{\bA^{(\vartheta)}}(k)-E(\vartheta)$ over $[0,2\pi]$ is independent of \(\vartheta\). In particular, $
\operatorname{Sf}(\mathcal L_{\mathbf A^{(0)}},E(0))=\operatorname{Sf}(\mathcal L_{\mathbf A^{(1)}},E(1))$.
\end{theorem}
\begin{proof}
By the $L^\infty$-continuity and uniform ellipticity of $\mathbf A^{(\vartheta)}$, Lemma~\ref{lem:continuity} implies that the family \(\mathcal L_{\mathbf A^{(\vartheta)}}(k)\) is jointly gap-continuous in \((\vartheta,k)\). The uniform gap condition \eqref{eq:homotopy-gap}, together with Lemma~\ref{lem:essential}, ensures that
$\mathcal L_{\mathbf A^{(\vartheta)}}(k)-E(\vartheta)$
is a self-adjoint Fredholm operator for every $(\vartheta,k)\in[0,1]\times[0,2\pi]$.
Furthermore, by \eqref{eq:bloch-gluing} the operators at $k=0$ and $k=2\pi$ are conjugate by the same unitary operator $\mathcal W$, independently of $\vartheta$. The homotopy invariance \eqref{eq:homotopy1} then gives
$\operatorname{Sf}(\mathcal L_{\mathbf A^{(0)}},E(0))
=\operatorname{Sf}(\mathcal L_{\mathbf A^{(1)}},E(1))$; the same argument on $[0,\vartheta]$ shows that the spectral flow is independent of $\vartheta$.
\end{proof}

\subsection{Proof of Theorem~\ref{thm:fixed}}
\begin{proof}
Use the linear interpolation
\[
 \bA^{(\vartheta)}=(1-\vartheta)\bA^{\mathrm{int}}_\eps+\vartheta\widehat \bA.
\]
It is $L^\infty$-continuous, Hermitian, periodic along the interface,
and uniformly elliptic by convexity. Since $\widehat \bA$ coincides with
$\bA^{\mathrm{int}}_\eps$ outside the strip $|s_1|\leq R$, the bulk
tensors of $\bA^{(\vartheta)}$ are $\bA^{\mathrm{SPB}}(\eps a)$ and
$\bA^{\mathrm{TRB}}(\eps b)$, independently of $\vartheta$. Fix $E\in I_\eps$
and take $E(\vartheta)\equiv E$. Its distance to the two closed bulk spectra
is positive and independent of $\vartheta$, which gives
\eqref{eq:homotopy-gap}.
Theorem~\ref{thm:homotopy} and Theorem~\ref{thm:flow} therefore give
\[
 \Sf(\widehat \cL,E)=\Sf(\cL_\eps,E)=-\sgn(m_{\mathrm{TRB}}).
\]
If $\widehat \cL(k)-E$ were invertible for every $k$, the spectral
flow would be zero, contradicting this equality. Hence
$E\in\sigma(\widehat \cL(k))$ for some $k\in\R/(2\pi\Z)$.
By Lemma~\ref{lem:essential}, $E$ is a discrete eigenvalue of this
operator. Norm-resolvent continuity ensures that, for $k'$ in a set of positive measure near $k$, the operators $\widehat\cL(k')$ have
spectrum arbitrarily close to $E$;
the Floquet decomposition therefore places $E$ in the spectrum of the
full interface operator. Since $E\in I_\eps$ was arbitrary, both
conclusions hold throughout this interval.
\end{proof}

\subsection{Proof of Theorem~\ref{thm:deform}}
\begin{proof}
The family $\bA^{(\vartheta)}$ and the reference energies $E(\vartheta)$ satisfy the hypotheses of
Theorem~\ref{thm:homotopy}; the gap condition \eqref{eq:deform-gap} is \eqref{eq:homotopy-gap}.
Since $\bA^{(0)}=\bA^{\mathrm{int}}_\eps$ and $E(0)\in I_\eps$,
Theorems~\ref{thm:homotopy} and~\ref{thm:flow} give
\[
 \Sf(\cL_{\bA^{(\vartheta)}},E(\vartheta))=\Sf(\cL_\eps,E(0))=-\sgn(m_{\mathrm{TRB}}),
 \qquad 0\leq\vartheta\leq1,
\]
which is \eqref{eq:deform-flow}. Now fix $\vartheta$. Since the spectral flow is nonzero,
$\cL_{\bA^{(\vartheta)}}(k)-E(\vartheta)$ is not invertible for some $k\in\R/(2\pi\Z)$.
By \eqref{eq:deform-gap} and Lemma~\ref{lem:essential}, $E(\vartheta)$ lies outside the essential
spectrum of this operator, and is therefore a discrete eigenvalue. The last assertion follows
as at the end of the proof of Theorem~\ref{thm:fixed}, with $\widehat\cL$ and $E$ replaced by
$\cL_{\bA^{(\vartheta)}}$ and $E(\vartheta)$.
\end{proof}

\section*{Acknowledgement}
W. Li was partially supported by the NSF grant DMS-2532730. J. Lin was partially supported by the NSF grant DMS-2410645 and the Research Support Program from Auburn University. H. Zhang was partially supported by the Hong Kong RGC grant GRF 16307024 and GRF 16301625. 

\section*{Declaration of AI usage}
ChatGPT 6 and Claude Opus 5.5 were used to assist with manuscript language editing and proof revisions.

\appendix
\renewcommand{\thesubsection}{\Alph{section}.\arabic{subsection}}
\renewcommand{\thetheorem}{\Alph{section}.\arabic{theorem}}

\section{The uniform limit of the boundary integral operator}\label{app:uniform}
In this section, we prove the uniform limit of the boundary integral operator stated in Proposition~\ref{prop:uniform}.
We focus on the case of the
spatial-symmetry-breakingperturbation $\bA^{\mathrm{SPB}}(\eps a)$ at $K_+$ when $M=m_{\mathrm{SPB}}=t_1a>0$. The other cases can be verified using the same method straightforwardly.
In Section~\ref{sec:newgoal}, we establish a sufficient condition for Proposition~\ref{prop:uniform}. Then we approximate the resolvent of the bulk Bloch operators $\cL^{\mathrm{SPB}}_\eps(\bp)$ at $z=\lambda_*+\eps h$ in Sections~\ref{app:nearDirac}--\ref{app:higher-bands}, where we consider Bloch modes close to the Dirac point in Section~\ref{app:nearDirac}, away from the Dirac quasimomentu within the bands forming the Dirac point in Section~\ref{app:awayDirac}, and all other bands in Section~\ref{app:higher-bands}. In Section~\ref{sec:cell_pot}, we construct functions in the cell whose boundary data provide the desired estimates on the layer potentials. 

\subsection{Restated goal}\label{sec:newgoal}
Throughout this section, we will denote
\[
\bp(\ell,\mu)=K_++\ell\bbeta_1+\mu\bbeta_2,\qquad
 \ell_\eps=\eps^{1/3},\qquad \rho=\eps+|\ell|+|\mu|,\qquad \mu=\eps\zeta,\qquad z=\lambda_*+\eps h,
\]
and we write $\bA_\eps:=\bA^{\mathrm{SPB}}(\eps a)$ and $\cL_\eps(\bp):=\cL^{\mathrm{SPB}}_\eps(\bp)$, so that $\cL_0(\bp)$ is the unperturbed bulk Bloch operator.
Fix an arbitrary $d\in(0,1)$ and let 
\begin{equation}\label{eq:Mpos}
M:=m_{\mathrm{SPB}}=t_1a>0
\end{equation} 
as in \eqref{eq:masses}.
Define the $\eps$-dependent region
\begin{equation}
\set_\eps:= \{(\eps,\zeta,h)\in\mathbb R^+\times \mathbb R\times\mathbb C: |\zeta|\leq\eps^{-1/2},\quad |h|\leq d|M|\}.
\end{equation}
By the proof of Lemma~\ref{lem:dispersion}, applied to the SPB medium, when $(\eps,\zeta,h)\in\set_\eps$ and $\eps$ is sufficiently small, $z$ belongs to the resolvent set of $\cL_\eps(\bp(\ell,\mu))$ for all real $\ell$.

We set $\cC^\pm:=\cC\cap\{\pm s_1>0\}$. Let $\lambda_{n,\eps}(\bp)$ and $\tilde u_{n,\eps}(\cdot;\bp)$, $n\geq1$, be the eigenvalues and the $L^2(\cC)$-normalized $\Lambda$-periodic eigenfunctions of $\cL_\eps(\bp)$. For $\eps=0$ we drop the subscript $\eps$ and use the notations $\cL_0(\bp)$, $\lambda_{n}(\bp)$ and $\tilde u_{n}(\cdot;\bp)$. For notational convenience, the two bands forming the Dirac point are labeled by $n=1,2$, and we set $N_D:=\{1,2\}$. Note that the bands with $n=1,2$ need not be the two lowest bands. Finally, $\tilde v_n:=e^{-\ii K_+\cdot\bx}v_n$ and $\tilde w_n:=e^{-\ii K_+\cdot\bx}w_n$, $n=1,2$, denote the $\Lambda$-periodic parts of the flux basis \eqref{eq:flux-bases} and of the rotation basis defined in Proposition~\ref{prop:dirac} at $K_+$.

We first clarify our goal and rewrite it in a convenient form. Consider $(\psi,\phi)\in\X:=H^{1/2}_{k_+}(\Gamma)\times H^{-1/2}_{k_+}(\Gamma)$.
Define
the matrix
\begin{equation}\label{eq:A-coefficient-matrix}
M_g=(g_{mn})_{m,n=1,2}=
\begin{pmatrix}\beta(M;h,\zeta)&\xi(M;h,\zeta)-\varsigma(M;h,\zeta)\\
\xi(M;h,\zeta)+\varsigma(M;h,\zeta)&\beta(M;h,\zeta)\end{pmatrix},
\end{equation}
and the operators
\begin{equation}\label{eq:A-four-finite-parts}
 \begin{aligned}
 \cS^{\rm f}\phi&=\sum_{m,n=1}^2 g_{mn}\gamma v_m \langle\gamma v_n,\phi\rangle_\Gamma,&
 \mathcal K^{\rm f}\psi&=\sum_{m,n=1}^2 g_{mn}\gamma v_m\langle \mathcal B_0v_n,\psi\rangle_\Gamma,\\
 \mathcal K^{*,{\rm f}}\phi&=\sum_{m,n=1}^2 g_{mn}\mathcal B_0v_m \langle\gamma v_n,\phi\rangle_\Gamma,&
 \mathcal N^{\rm f}\psi&=\sum_{m,n=1}^2 g_{mn}\mathcal B_0v_m\langle \mathcal B_0v_n,\psi\rangle_\Gamma .
 \end{aligned}
\end{equation}
Here $\gamma$ is the trace operator on $\Gamma$,  $\mathcal B_0$ is the conormal derivative of the operator $-\nabla\cdot \bA_0\nabla$ on $\Gamma$ (since $v_n$ solves the unperturbed equation across $\Gamma$, both sides of $\Gamma$ give the same trace and conormal derivative), and $\langle \cdot,\cdot\rangle_\Gamma$ represents the $H^{s}_{k_+}(\Gamma)$-$H^{-s}_{k_+}(\Gamma)$ pairing, in which the first component gets conjugated. Moreover, $\cS_\eps$, $\mathcal K_\eps$, $\mathcal K_\eps^*$, $\mathcal N_\eps$ denote the boundary operators \eqref{eq:boundary-definitions} of the SPB medium at the spectral parameter $z=\lambda_*+\eps h$ and the parallel quasimomentum $k_++\eps\zeta$, and $\cS_0$, $\mathcal K_0$, $\mathcal K_0^*$, $\mathcal N_0$ are defined in \eqref{eq:T0}. 
In this appendix, we will prove $\mathcal T_0$ is well defined in Lemma~\ref{lem:A-pv} the following sufficient condition for Proposition~\ref{prop:uniform}.
\begin{lemma}\label{lem:newgoal}
Suppose $M>0$. The following estimates hold uniformly for $(\eps,\zeta,h)\in\set_\eps$ when $\eps\to0^+$:
\begin{equation}\label{eq:A-four-goals}
\begin{aligned}
\|\mathcal M(\eps\zeta)^{-1}\cS_\eps\mathcal M(\eps\zeta)-\cS_0-\cS^{\rm f}\|_{H^{-1/2}_{k_+}(\Gamma)\to H^{1/2}_{k_+}(\Gamma)}&\leq C\eps^{1/6},\\
\|\mathcal M(\eps\zeta)^{-1}\mathcal K_\eps\mathcal M(\eps\zeta)-\mathcal K_0-\mathcal K^{\rm f}\|_{H^{1/2}_{k_+}(\Gamma)\to H^{1/2}_{k_+}(\Gamma)}&\leq C\eps^{1/6},\\
\|\mathcal M(\eps\zeta)^{-1}\mathcal K_\eps^*\mathcal M(\eps\zeta)-\mathcal K_0^*-\mathcal K^{*,{\rm f}}\|_{H^{-1/2}_{k_+}(\Gamma)\to H^{-1/2}_{k_+}(\Gamma)}&\leq C\eps^{1/6},\\
\|\mathcal M(\eps\zeta)^{-1}\mathcal N_\eps\mathcal M(\eps\zeta)-\mathcal N_0-\mathcal N^{\rm f}\|_{H^{1/2}_{k_+}(\Gamma)\to H^{-1/2}_{k_+}(\Gamma)}&\leq C\eps^{1/6}.
\end{aligned}
\end{equation}
\end{lemma}
We first prove:
\begin{lemma}\label{lem:A-suffices}
Lemma~\ref{lem:newgoal} implies the expansion of $\mathcal T_{\mathrm{SPB},\eps}(h,\zeta)$ in Proposition~\ref{prop:uniform} at $K_+$ when $M>0$.
\end{lemma}
\begin{proof}
Recall that $v_1,v_2$ are the functions of the flux basis \eqref{eq:flux-bases} at $K_+$, and that $\vec v_n=(\gamma v_n,\mathcal B_0v_n)^T$. By \eqref{eq:finite-rank-matrices},
\begin{equation}
\begin{aligned}
&\mathcal F(M;h,\zeta)\begin{pmatrix}
\vec v_1&\vec v_2
\end{pmatrix}\\
=&(\beta(M;h,\zeta)\mathcal P+\xi(M;h,\zeta)\mathcal Q+\varsigma(M;h,\zeta)\mathcal O)\begin{pmatrix}
\vec v_1&\vec v_2
\end{pmatrix} \\
=&\begin{pmatrix}
\vec v_1&\vec v_2
\end{pmatrix}
(\beta(M;h,\zeta)\ii v\bsigma_3+\xi(M;h,\zeta)v\bsigma_2+\varsigma(M;h,\zeta)\ii v\bsigma_1)\\
=&\begin{pmatrix}
\vec v_1&\vec v_2
\end{pmatrix}\ii v
\begin{pmatrix}
\beta&-(\xi-\varsigma)\\
\xi+\varsigma & -\beta
\end{pmatrix},
\end{aligned}
\end{equation}
and $\mathcal F(M;h,\zeta)|_Y=0$.
By the decomposition $\X=X\oplus Y$ in Section~\ref{sec:flux-basis}, $(\psi,\phi) = \frac{c_1(\psi,\phi)}{\ii v}\vec v_1-\frac{c_2(\psi,\phi)}{\ii v}\vec v_2 + \vec y$, where $\vec y\in Y$.
Using
\[
 c_n(\psi,\phi)
 =\langle\gamma v_n,\phi\rangle_\Gamma
  -\langle \mathcal B_0v_n,\psi\rangle_\Gamma,
\]
it can be easily verified that
\begin{align*}
\mathcal F(M;h,\zeta)\begin{pmatrix}
\psi\\\phi
\end{pmatrix} 
&=\begin{pmatrix}
\vec v_1&\vec v_2
\end{pmatrix}\ii v
\begin{pmatrix}
\beta&-(\xi-\varsigma)\\
\xi+\varsigma & -\beta
\end{pmatrix}
\begin{pmatrix}
\frac{c_1(\psi,\phi)}{\ii v}\\-\frac{c_2(\psi,\phi)}{\ii v}
\end{pmatrix}\\
&=\begin{pmatrix}
\vec v_1&\vec v_2
\end{pmatrix}
M_g
\begin{pmatrix}
c_1(\psi,\phi)\\c_2(\psi,\phi)
\end{pmatrix}
=
\begin{pmatrix}
-\mathcal K^{\rm f}& \mathcal S^{\rm f}\\
-\mathcal N^{\rm f}&\mathcal K^{*,\rm f}
\end{pmatrix}
\begin{pmatrix}
\psi\\\phi
\end{pmatrix}.
\end{align*}
In view of \eqref{eq:boundary-matrix} and the definition of $\mathcal T_{\mathrm{SPB},\eps}(h,\zeta)$, the claim follows.
\end{proof}

\subsection{Near the Dirac point}\label{app:nearDirac}
In this subsection, we consider $n=1,2$ on the region $|\ell|<\ell_\eps$.
\begin{proposition}[{\cite[Proposition~12 and Remark~17]{li2026}}]\label{lem:Koneeps}
Suppose $M>0$ and $\eps>0$. The following holds for the eigenvalue problem of $\cL_\eps(\bp(\ell,\mu))$ when $\eps,|\ell|,|\mu|\ll 1$:
\begin{itemize}
    \item [(i)] The dispersion relations attain the expansions
\begin{equation}\label{eq:lameps}
\begin{aligned}
\lambda_{1,\eps}(\bp(\ell,\mu)) &= \lambda_*  - \sqrt{\eps^2 M^2 + v^2 | \ell+\mu\bar\tau |^2}(1+O(\rho)), \\
\lambda_{2,\eps}(\bp(\ell,\mu)) &= \lambda_*  + \sqrt{\eps^2 M^2 + v^2 | \ell+\mu\bar\tau |^2}(1+O(\rho)).
\end{aligned}
\end{equation}

\item[(ii)]
The periodic parts of the corresponding Bloch modes take the form
\begin{equation}\label{eq:uepsp}
\begin{aligned}
\tilde u_{1,\eps}(\bx;\bp(\ell,\mu))&=\left( - \overline{L(\eps,\ell,\mu)} \tilde w_1 + \tilde w_2  +O(\rho) \right)\frac{1}{\sqrt{1+|L(\eps,\ell,\mu)|^2+O(\rho)}},\\
\tilde u_{2,\eps}(\bx;\bp(\ell,\mu))&=\left( \tilde w_1 + L(\eps,\ell,\mu) \tilde w_2  +O(\rho) \right)\frac{1}{\sqrt{1+|L(\eps,\ell,\mu)|^2+O(\rho)}}.
\end{aligned}
\end{equation}
\end{itemize}
Here,
\begin{equation}\label{eq:Lmu}
L(\eps,\ell,\mu):= \frac{\theta_*(\ell+\mu\overline{\tau})}{|\eps M|+ \sqrt{\eps^2 M^2 + v^2  | \ell+\mu\bar\tau |^2}},
\end{equation}
and the big-$O$ notations have the following meaning. The first $O(\rho)$ term in each equation in \eqref{eq:uepsp} represents a  function of order $\rho$ in the $H^1(\cC)$ norm. The other $O(\rho)$ terms in \eqref{eq:lameps} and \eqref{eq:uepsp} represent  complex numbers of order $\rho$. If $M<0$, then {\rm (i)} still holds, and {\rm (ii)} holds with $-\overline L\tilde w_1+\tilde w_2$ and $\tilde w_1+L\tilde w_2$ replaced by $\tilde w_1-L\tilde w_2$ and $\overline L\tilde w_1+\tilde w_2$, respectively.
\end{proposition}

\begin{lemma}\label{lem:A-near}
Suppose $M>0$.  The following estimate holds in $H^1_\per(\cC)\otimes H^1_\per(\cC)$ uniformly for $(\eps,\zeta,h)\in\set_\eps$ and $|\ell|\leq\ell_\eps$ when $\eps\to0^+$, the integral kernel of $(\cL_\eps(\bp)-z)^{-1}$ satisfies:
\begin{equation}\label{eq:A-near}
\begin{aligned}
&\sum_{n=1,2} \frac{\tilde u_{n,\eps}(\bx;\bp(\ell,\mu))\overline{\tilde u_{n,\eps}(\by;\bp(\ell,\mu))} }{\lambda_{n,\eps}(\bp(\ell,\mu))-z}\\
&\qquad=\begin{pmatrix}
\tilde v_1(\bx)&\tilde v_2(\bx)
\end{pmatrix}
\frac{\eps h\bI_2+v(\ell-\eps\zeta/2)\bsigma_3+\eps M\bsigma_1+\tfrac{\sqrt3v}{2}\eps\zeta\bsigma_2}
{v^2(\ell-\eps\zeta/2)^2+\eps^2r_M^2} \overline{\begin{pmatrix}
\tilde v_1(\by)\\ \tilde v_2(\by)
\end{pmatrix}}+O(1),
\end{aligned}
\end{equation}
where \[r_M=\sqrt{M^2+\tfrac34v^2\zeta^2-h^2}.\]
\end{lemma}
\begin{proof}
In this proof, we will use the abbreviated notation $\bp:=\bp(\ell,\mu)$. Note that this local notation is different from the one used in the next subsections. We assume $M>0$ in this proof.

Observe
\begin{equation}\label{eq:close}
\sum_{n=1,2} \frac{\tilde u_{n,\eps}(\bx;\bp)\overline{\tilde u_{n,\eps}(\by;\bp)} }{\lambda_{n,\eps}(\bp)-z} =  (\cL_\eps(\bp)-z)^{-1}\begin{pmatrix}
\tilde u_{1,\eps}(\bx;\bp)&\tilde u_{2,\eps}(\bx;\bp)
\end{pmatrix}\overline{\begin{pmatrix}
\tilde u_{1,\eps}(\by;\bp)\\ \tilde u_{2,\eps}(\by;\bp)
\end{pmatrix}} .
\end{equation}
Since $\tilde u_{n,\eps}(\bp)$ are $L^2$-normalized eigenfunctions in the fundamental cell, we have
\begin{equation}
(\cL_\eps(\bp)-z)\begin{pmatrix}
\tilde u_{1,\eps}(\bp)&\tilde u_{2,\eps}(\bp)
\end{pmatrix}
=\begin{pmatrix}
\tilde u_{1,\eps}(\bp)&\tilde u_{2,\eps}(\bp)
\end{pmatrix}(\bH_\eps(\bp)-z\bI_2),
\end{equation}
where
\[(\bH_\eps(\bp))_{m,n=1,2}:=\langle \tilde u_{m,\eps}(\bp),\cL_\eps(\bp) \tilde u_{n,\eps}(\bp)\rangle_{\cC}.\]
Thus we obtain
\begin{equation}
 (\cL_\eps(\bp)-z)^{-1}\begin{pmatrix}
\tilde u_{1,\eps}(\bp)&\tilde u_{2,\eps}(\bp)
\end{pmatrix}
=\begin{pmatrix}
\tilde u_{1,\eps}(\bp)&\tilde u_{2,\eps}(\bp)
\end{pmatrix}(\bH_\eps(\bp)-z\bI_2)^{-1}.
\end{equation}

To approximate $(\bH_\eps(\bp)-z\bI_2)^{-1}$, recall that by Proposition~\ref{prop:bloch},
\[\Bigl(\langle \tilde w_m, \cL_\eps(\bp) \tilde w_n\rangle_{\cC}\Bigr)_{m,n=1,2} = \lambda_*\bI_2+M_w+O(\rho^2)\quad \text{in}\; \mathbb C^{2\times2},\]
where
\begin{equation}
M_w:= \ell\begin{pmatrix}
0&\overline{\theta_*}\\
\theta_*&0
\end{pmatrix} + \mu\begin{pmatrix}
0&\tau\overline{\theta_*}\\
\overline{\tau}\theta_*&0
\end{pmatrix} + \eps\begin{pmatrix}
M&0\\
0&-M
\end{pmatrix}.
\end{equation}
By \eqref{eq:uepsp},
\begin{equation}\label{eq:A-MA}
\begin{pmatrix}
\tilde u_{1,\eps}(\bp)&\tilde u_{2,\eps}(\bp)
\end{pmatrix}
=\begin{pmatrix}
\tilde w_1&\tilde w_2
\end{pmatrix}
\A +O(\rho)\quad\text{in}\;(H^1(\cC))^2,\qquad\text{where}\;\A=\frac{1}{\sqrt{1+|L|^2}}
\begin{pmatrix}
-\overline{L}&1\\
1&L
\end{pmatrix}
\end{equation}
is a unitary matrix. Moreover, $(\cL_\eps(\bp)-\lambda_*)\tilde w_n=O(\rho)$ in $H^{-1}_\per(\cC)$, because $(\cL_0(K_+)-\lambda_*)\tilde w_n=0$ and $\cL_\eps(\bp)-\cL_0(K_+)=O(\rho)$ as an operator from $H^{1}_\per(\cC)$ to $H^{-1}_\per(\cC)$. Since
\[ \Bigl(\langle \tilde u_{m,\eps}(\bp),(\cL_\eps(\bp)-\lambda_*) \tilde u_{n,\eps}(\bp)\rangle_{\cC}\Bigr)_{m,n=1,2} = \A^{-1}\Bigl(\langle \tilde w_m,(\cL_\eps(\bp)-\lambda_*) \tilde w_n\rangle_{\cC} \Bigr)_{m,n=1,2}\A +O(\rho^2),\]
we have
\begin{equation}
\|\bH_\eps(\bp) - \bH_\eps^{(1)}(\bp)\|\leq C\rho^2,\qquad\text{where}\; \bH_\eps^{(1)}(\bp):= \lambda_*\bI_2+\A^{-1}M_w\A.
\end{equation}
By \eqref{eq:lameps}, the identity $M_w^2=(\eps^2M^2+v^2|\ell+\mu\bar\tau|^2)\bI_2$ and $|h|\leq d|M|$, we have
\begin{equation}\label{eq:A-inverse-errors}
\|(\bH_\eps^{(1)}(\bp)-z\bI_2)^{-1}\|+\|(\bH_\eps(\bp)-z\bI_2)^{-1}\|\leq C/\rho.
\end{equation}
Thus,
\begin{equation}
\begin{aligned}
&\|(\bH_\eps(\bp)-z\bI_2)^{-1}-(\bH_\eps^{(1)}(\bp)-z\bI_2)^{-1}\| \\
&\qquad= \|(\bH_\eps(\bp)-z\bI_2)^{-1}\Big(\bH_\eps^{(1)}(\bp)-\bH_\eps(\bp)\Big)(\bH_\eps^{(1)}(\bp)-z\bI_2)^{-1}\| \leq C.
\end{aligned}
\end{equation}

Consequently, \eqref{eq:close} equals the following expression in $H^1_\per(\cC)\otimes H^1_\per(\cC)$:
\begin{equation}
\begin{aligned}
&\begin{pmatrix}
\tilde u_{1,\eps}(\bx;\bp)&\tilde u_{2,\eps}(\bx;\bp)
\end{pmatrix}(\bH_\eps(\bp)-z\bI_2)^{-1}\overline{\begin{pmatrix}
\tilde u_{1,\eps}(\by;\bp)\\ \tilde u_{2,\eps}(\by;\bp)
\end{pmatrix}} \\
=&\left(\begin{pmatrix}
\tilde v_1(\bx)&\tilde v_2(\bx)
\end{pmatrix}\B\A+O(\rho)\right)\left((\bH_\eps^{(1)}(\bp)-z\bI_2)^{-1}+O(1)\right)\left(\A^{-1}\B^{-1}
\overline{\begin{pmatrix}
\tilde v_1(\by)\\ \tilde v_2(\by)
\end{pmatrix} }+O(\rho)\right)\\
=&\begin{pmatrix}
\tilde v_1(\bx)&\tilde v_2(\bx)
\end{pmatrix}
\B\A(\bH_\eps^{(1)}(\bp)-z\bI_2)^{-1}\A^{-1}\B^{-1}
\overline{\begin{pmatrix}
\tilde v_1(\by)\\ \tilde v_2(\by)
\end{pmatrix}}+O(\rho)\,\|(\bH_\eps^{(1)}(\bp)-z\bI_2)^{-1}\| +O(1),
\end{aligned}
\end{equation}
and the last two terms are $O(1)$ by \eqref{eq:A-inverse-errors}.
Here we used the following relation, which follows from \eqref{eq:flux-bases}, in the first equality:
\begin{equation}\label{eq:A-MB}
\begin{pmatrix}
\tilde w_1&\tilde w_2
\end{pmatrix}
=\begin{pmatrix}
\tilde v_1&\tilde v_2
\end{pmatrix}
\B ,\qquad\text{where}\; \B=\frac{1}{\sqrt2}
\begin{pmatrix}
\frac{\theta_*}{v}&1\\
\frac{\theta_*}{v}&-1
\end{pmatrix}
\end{equation}
is a unitary matrix.
It is straightforward to verify, using $\tau=-\frac12+\ii\frac{\sqrt3}{2}$ and $\mu=\eps\zeta$, that
\begin{equation}
\begin{aligned}
\B\A&(\bH_\eps^{(1)}(\bp)-z\bI_2)^{-1}\A^{-1}\B^{-1}=
\Big(\B\A(\bH_\eps^{(1)}(\bp)-z\bI_2)\A^{-1}\B^{-1}\Big)^{-1}
\\
&=(\B M_w\B^{-1} -\eps h\bI_2)^{-1}
=\frac{\eps h\bI_2+v(\ell-\eps\zeta/2)\bsigma_3+\eps M\bsigma_1+\tfrac{\sqrt3v}{2}\eps\zeta\bsigma_2}{v^2(\ell-\eps\zeta/2)^2+\eps^2r_M^2}.
\end{aligned}
\end{equation}
The proof is finished.
\end{proof}

\begin{lemma}\label{lem:A-near-int}
Suppose $M>0$. The following estimate holds in $H^1_\per(\cC)\otimes H^1_\per(\cC)$ uniformly for $(\eps,\zeta,h)\in\set_\eps$ when $\eps\to0^+$:
\begin{equation}\label{eq:A-near-int}
\begin{aligned}
&\sum_{n=1,2}\frac{1}{2\pi}\int_{-\ell_\eps}^{\ell_\eps} \frac{\tilde u_{n,\eps}(\bx;\bp(\ell,\mu))\overline{\tilde u_{n,\eps}(\by;\bp(\ell,\mu))} }{\lambda_{n,\eps}(\bp(\ell,\mu))-z}\,d\ell \\
=&\begin{pmatrix}
\tilde v_1(\bx)&\tilde v_2(\bx)
\end{pmatrix}
\begin{pmatrix}\beta(M;h,\zeta)&\xi(M;h,\zeta)-\varsigma(M;h,\zeta)\\
\xi(M;h,\zeta)+\varsigma(M;h,\zeta)&\beta(M;h,\zeta)\end{pmatrix}\overline{\begin{pmatrix}
\tilde v_1(\by)\\ \tilde v_2(\by)
\end{pmatrix}}+O(\eps^{1/6}).
\end{aligned}
\end{equation}

\end{lemma}
\begin{proof}
Since the matrix in \eqref{eq:A-near-int} equals $\frac{1}{2vr_M}\bigl(h\bI_2+M\bsigma_1+\tfrac{\sqrt3v}{2}\zeta\bsigma_2\bigr)$ and $|\zeta|\leq\eps^{-1/2}$, this lemma follows from Lemma~\ref{lem:A-near} and the relations
\begin{align}
\int_{-\ell_\eps}^{\ell_\eps}& O(1) \,d\ell = O(\eps^{1/3}),\label{eq:intO1}\\
 I_0&:=\eps\frac1{2\pi}\int_{-\ell_\eps}^{\ell_\eps}
       \frac{\dd\ell}{v^2(\ell-\eps\zeta/2)^2+\eps^2r_M^2} = \frac1{2v r_M}+O(\eps^{2/3}),
\label{eq:A-even-integral}\\
I_1&:=\frac1{2\pi}\int_{-\ell_\eps}^{\ell_\eps}
       \frac{v(\ell-\eps\zeta/2)\dd\ell}
            {v^2(\ell-\eps\zeta/2)^2+\eps^2r_M^2} = O(\eps^{1/6}).
\label{eq:A-odd-integral}
\end{align}
Equation~\eqref{eq:intO1} follows from $\ell_\eps=\eps^{1/3}$.
We obtain \eqref{eq:A-even-integral} by observing that
\[\frac1{2\pi}\eps\int_{\mathbb R}
       \frac{\dd s}{v^2s^2+\eps^2r_M^2}
 =\frac1{2v r_M},\]
and, since $\Re(r_M^2)>0$ and $\eps|\zeta|/2\leq\ell_\eps/2$,
\begin{equation}
\begin{aligned}
\left|\eps\int_{|s|>\ell_\eps-\eps|\zeta|/2}
       \frac{\dd s}{v^2s^2+\eps^2r_M^2}\right|
 \leq \eps\int_{|s|>\ell_\eps-\eps|\zeta|/2}
       \frac{\dd s}{v^2s^2}
=\frac{2\eps}{v^2(\ell_\eps-\eps|\zeta|/2)}=O(\eps^{2/3}).
\end{aligned}
\end{equation}
For \eqref{eq:A-odd-integral}, since the integrand is odd in $s=\ell-\eps\zeta/2$,
we obtain
\begin{equation}\label{eq:A-logarithm}
 |I_1|= \frac{1}{2\pi}\left|\int_{\ell_\eps- \eps|\zeta|/2}^{\ell_\eps+ \eps|\zeta|/2}\frac{vs}{v^2s^2+\eps^2r_M^2}\,ds\right|
 \leq
 \frac{1}{2\pi}\int_{\ell_\eps- \eps|\zeta|/2}^{\ell_\eps+ \eps|\zeta|/2}\frac{1}{vs}\,ds
=O\Bigl( \frac{\eps|\zeta|}{\ell_\eps}\Bigr)
 = O(\eps^{1/6}).
\end{equation}
\end{proof}

\subsection{The two Dirac bands away from the crossing}\label{app:awayDirac}
In this subsection, we focus on $n=1,2$ and $\ell_\eps<|\ell|\leq \ell_0$.

Now we provide some definitions and estimates. From now on, we denote
\[\bp:=\bp(\ell,0),\quad \bp':=\bp(\ell,\mu).\]

First, since $\bA_\eps=\bA_0+O(\eps)$ in $L^\infty$ by Assumption~\ref{ass:perturbation}, we have
\begin{equation}\label{eq:diff_L}
\|\cL_\eps(\bp')-(\lambda_*+\eps h) -(\cL_0(\bp)-\lambda_*)\|_{H^{1}_\per(\cC)\to H^{-1}_\per(\cC)}=O(\eps+|\bp'-\bp|)=O(\eps+|\mu|) \quad\text{for all}\;\ell.
\end{equation}
Let $\omega\in\mathbb C$ be in the resolvent set of $\cL_\eps(\bp)$.
When $\eps$ and $\bp$ are bounded, there exists a constant $C_3$, such that the pairing
\[\langle \bA_\eps(\nabla +\ii\bp)u,(\nabla +\ii\bp)u\rangle_{\cC}+C_3\langle u,u\rangle_{\cC}\]
is equivalent to the $H^1(\cC)$ pairing.
Thus there exists a $C_4$, such that
\begin{equation}\label{eq:res_z}
\|(\cL_\eps(\bp)-\omega)^{-1}\|_{H^{-1}_\per(\cC)\to H^1_\per(\cC)}\leq C_4\sup_{n}\frac{C_3+\lambda_{n,\eps}(\bp)}{|\lambda_{n,\eps}(\bp)-\omega|}.
\end{equation}
By the min--max principle, the $n$-th eigenvalue of $\cL_\eps(\bp)$ in increasing order, counted with multiplicity, equals
\[
\min_{S\subset H^1_\per(\cC),\dim S=n}\ \max_{\tilde u\in S,\|\tilde u\|_{L^2(\cC)}=1}\langle \bA_\eps(\nabla+\ii\bp) \tilde u,(\nabla+\ii\bp)\tilde u\rangle_{\cC}.
\]
Comparing the forms at $(\eps,\bp')$ and $(0,\bp)$, we obtain, for every band and hence also in the labelling of Section~\ref{sec:newgoal},
\begin{equation}\label{eq:diff_L1}
|\lambda_{n,\eps}(\bp')-\lambda_{n}(\bp)|=O\bigl((\eps+|\mu|)(C_3+\lambda_n(\bp))\bigr)\quad\text{for all}\;\ell\;\text{and}\;n.
\end{equation}

Next we introduce projection operators and resolvents that treat the Dirac point separately.
At $\ell=0$ the two Dirac bands equal $\lambda_*$ and, by Assumption~\ref{ass:bulk}(ii), all other bands are at a positive distance from $\lambda_*$.
By continuity, there exist $\ell_0>0$ and constants $0<C_1<C_0<C_2$, such that
\[|\lambda_n(\bp(\ell,0))-\lambda_*|\begin{cases}
<C_1\quad n\in N_D\\
>C_2\quad n\notin N_D
\end{cases}\qquad \text{when}\;|\ell|\leq \ell_0.
\]
Define the projection operator
\begin{equation}\label{eq:A-projection}
P^D_{\eps}(\bp)=-\frac{1}{2\pi\ii}\int_{|w-\lambda_*|=C_0}(\cL_\eps(\bp)-w)^{-1}\,dw.
\end{equation}
We have
\begin{equation}\label{eq:diff_P}
P^D_{\eps}(\bp')-P^D_0(\bp)=O(\eps+|\bp'-\bp|) =O(\eps+|\mu|)\quad\text{in}\;H^{-1}_\per(\cC)\to H^{1}_\per(\cC) \;\text{when}\;|\ell|\leq \ell_0.
\end{equation}
Here we have used
\begin{equation}
\begin{aligned}
P^D_{\eps}(\bp')-P^D_0(\bp)&=-\frac{1}{2\pi\ii}\int_{|w-\lambda_*|=C_0}(\cL_\eps(\bp')-w)^{-1} - (\cL_0(\bp)-w)^{-1}\,dw\\
&=-\frac{1}{2\pi\ii}\int_{|w-\lambda_*|=C_0}(\cL_\eps(\bp')-w)^{-1}( \cL_0(\bp)-\cL_\eps(\bp') )(\cL_0(\bp)-w)^{-1}\,dw
\end{aligned}
\end{equation}
and $\|(\cL_\eps(\bp')-w)^{-1}\|_{H^{-1}_\per(\cC)\to H^{1}_\per(\cC)}=O(1)$ on $|w-\lambda_*|=C_0$ when $\eps\to0^+$ and $|\ell|\leq \ell_0$, which follows from \eqref{eq:res_z}.
Here we have used the resolvent identity
\[A^{-1}-B^{-1}=A^{-1}(B-A)B^{-1}.\]
Note that we do not have the smallness of $\tilde u_{n,\eps}(\bp')-\tilde u_n(\bp)$ individually for $n=1,2$, but the projections $\sum_{n=1,2}\tilde u_{n,\eps}(\bp')\langle \tilde u_{n,\eps}(\bp'),\cdot\rangle_{\cC} $ and $\sum_{n=1,2}\tilde u_{n}(\bp)\langle \tilde u_{n}(\bp),\cdot\rangle_{\cC} $ only differ by $O(\eps+|\mu|)$.
We define the following resolvents and projected resolvents.
\begin{definition}\label{lem:resolvents}
For $(\eps,\zeta,h)\in\set_\eps$, define
\begin{equation}
\begin{aligned}
R_\eps(\bp')&:= (\cL_\eps(\bp')-(\lambda_*+\eps h))^{-1},\\
R^D_\eps(\bp')&:= P^D_\eps(\bp')(\cL_\eps(\bp')-(\lambda_*+\eps h))^{-1}P^D_\eps(\bp'),\\
R^\perp_\eps(\bp')&:= (I-P^D_\eps(\bp'))(\cL_\eps(\bp')-(\lambda_*+\eps h))^{-1}(I-P^D_\eps(\bp')).
\end{aligned}
\end{equation}
\end{definition}
\begin{remark}\label{rem:A-resolvents}
In Definition~\ref{lem:resolvents}, the spectral parameters are specified and  depend on $\eps$. For $\eps=0$ as an example,
\[R_0(\bp)=(\cL_0(\bp)-\lambda_*)^{-1},\]
which is defined for $0<|\ell|\leq\pi$; similarly, $R_0^D(\bp)$ is defined for $0<|\ell|\leq\ell_0$.
The resolvents can be represented in terms of the eigensystem of $\cL_\eps(\bp')$. For example,
\[R_\eps(\bp')\sim \sum_{n\geq1} \frac{\tilde u_{n,\eps}(\bx;\bp')\overline{\tilde u_{n,\eps}(\by;\bp')} }{\lambda_{n,\eps}(\bp')-(\lambda_*+\eps h)}.\]
Here the $\sim$ symbol means
\[R_\eps(\bp')f(\bx) = \sum_{n\geq1} \frac{\tilde u_{n,\eps}(\bx;\bp')\langle\tilde u_{n,\eps}(\cdot;\bp'),f\rangle_{\cC} }{\lambda_{n,\eps}(\bp')-(\lambda_*+\eps h)}\quad\text{for}\;f\in H^{-1}_\per(\cC).\]
The same holds for $R^D_\eps(\bp')$ and $R^\perp_\eps(\bp')$, with the sums taken over $n\in N_D$ and $n\notin N_D$, respectively. In particular, an estimate in $H^1_\per(\cC)\otimes H^1_\per(\cC)$ for these kernels implies the same estimate for the corresponding operators from $H^{-1}_\per(\cC)$ to $H^1_\per(\cC)$.
\end{remark}

The kernels of the layer potentials in Proposition~\ref{prop:uniform} are obtained from
\[\frac{1}{2\pi}\int_{|\ell|\leq \pi}R_\eps(\bp')\,d\ell.\]

Now we are ready to derive our estimate for $n=1,2$ and $\ell_\eps<|\ell|\leq \ell_0$.
\begin{lemma}\label{lem:A-away}
As operators from $H^{-1}_\per(\cC)$ to $H^1_\per(\cC)$ the following estimate holds uniformly for $(\eps,\zeta,h)\in\set_\eps$ when $\eps\to0^+$:
\begin{equation}
\frac{1}{2\pi}\int_{\ell_\eps<|\ell|\leq\ell_0}R^D_\eps(\bp')\,d\ell
=\frac{1}{2\pi}\int_{\ell_\eps<|\ell|\leq\ell_0}R^D_0(\bp)\,d\ell+O(\eps^{1/6}).
\end{equation}

\end{lemma}
\begin{proof}
It suffices to show that as an operator from $H^{-1}_\per(\cC)$ to $ H^{1}_\per(\cC)$, when $\ell_\eps<|\ell|\leq\ell_0$,
\begin{equation}\label{eq:ker_far_D}
R^D_0(\bp) - R^D_\eps(\bp')= O\Bigl(\frac{\eps+|\mu|}{\ell^2}\Bigr),
\end{equation}
as $\int_{\ell_\eps<|\ell|\leq\ell_0} \frac{\eps+|\mu|}{\ell^2}\,d\ell=O(\frac{\eps+|\mu|}{\ell_\eps})=O(\eps^{1/6})$.
Consider
\begin{equation}\label{eq:res_diff_comp_D}
R^D_0(\bp)\Big((\cL_\eps(\bp')-(\lambda_*+\eps h))- (\cL_0(\bp)-\lambda_*)\Big)R^D_\eps(\bp')
=R^D_0(\bp)P^D_\eps(\bp') -P^D_0(\bp)R^D_\eps(\bp').
\end{equation}
The norm of the difference between the left side of \eqref{eq:ker_far_D} and the right side of \eqref{eq:res_diff_comp_D} is bounded by $O(\frac{\eps+|\mu|}{|\ell|})$ because of \eqref{eq:diff_P} and
\begin{equation}\label{eq:A-D-bounds}
\|R^D_0(\bp)\|_{H^{-1}_\per(\cC)\to H^{1}_\per(\cC)}\leq\frac{C}{|\ell|},\quad\|R^D_\eps(\bp')\|_{H^{-1}_\per(\cC)\to H^{1}_\per(\cC)}\leq\frac{C}{|\ell|} \quad \text{when}\; \ell_\eps<|\ell|\leq\ell_0.
\end{equation}
These two bounds follow from \eqref{eq:res_z}.
Using \eqref{eq:diff_L} and \eqref{eq:A-D-bounds},
we obtain that the norm of the left side of \eqref{eq:res_diff_comp_D} is of order $O(\frac{\eps+|\mu|}{\ell^2})$.
Thus the proof is finished.
\end{proof}

The unperturbed resolvent $R^D_0(\bp)$ is singular at $\ell=0$. The following lemma shows that its integral over $|\ell|\leq\ell_0$ exists as a principal value.
\begin{lemma}\label{lem:A-pv}
As operators from $H^{-1}_\per(\cC)$ to $H^1_\per(\cC)$, when $0<|\ell|\leq\ell_0$,
\begin{equation}\label{eq:A-pv}
R^D_0(\bp)=\frac{1}{v\ell}\Bigl(\tilde v_1\langle\tilde v_1,\cdot\rangle_{\cC}-\tilde v_2\langle\tilde v_2,\cdot\rangle_{\cC}\Bigr)+O(1).
\end{equation}
Consequently, the limit
$\lim_{\delta\to0^+}\int_{\delta<|\ell|\leq\ell_0}R^D_0(\bp)\,d\ell$ exists, and
$\int_{\delta<|\ell|<\ell_\eps}R^D_0(\bp)\,d\ell=O(\ell_\eps)$ uniformly for $0<\delta<\ell_\eps$.
\end{lemma}
\begin{proof}
By \cite[Lemma~19]{li2026}, for small $|\ell|$ the two Dirac bands of $\cL_0(\bp(\ell,0))$ are $\lambda_*\pm v\ell(1+O(\ell))$, and the periodic parts of the corresponding normalized Bloch modes are $\tilde v_1+O(\ell)$ and $\tilde v_2+O(\ell)$ in $H^1_\per(\cC)$, respectively. This gives \eqref{eq:A-pv}. The first term on the right side of \eqref{eq:A-pv} is odd in $\ell$, so its integral over $\delta<|\ell|<\ell_\eps$ vanishes.
\end{proof}

\subsection{All other bands}\label{app:higher-bands}
In this section, we consider the following two cases: (a) $n\notin N_D$ and $|\ell|\leq \ell_0$; and (b) $n\geq1$ and $\ell_0<|\ell|\leq\pi$. The results are stated in Lemmas~\ref{lem:notD_close} and~\ref{lem:all_far}.

\begin{lemma}\label{lem:notD_close}
As operators from $H^{-1}_\per(\cC)$ to $H^1_\per(\cC)$ the following estimate holds uniformly for $(\eps,\zeta,h)\in\set_\eps$ when $\eps\to0^+$:
\begin{equation}\label{eq:nD_close}
\frac{1}{2\pi}\int_{|\ell|\leq\ell_0}R^\perp_\eps(\bp')\,d\ell
=\frac{1}{2\pi}\int_{|\ell|\leq\ell_0}R^\perp_0(\bp)\,d\ell+O(\eps^{1/6}).
\end{equation}
\end{lemma}
\begin{proof}
We only need to show that as an operator from $H^{-1}_\per(\cC)$ to $ H^{1}_\per(\cC)$, when $|\ell|\leq\ell_0$,
\begin{equation}\label{eq:res_diff_pro}
\begin{aligned}
R^\perp_0(\bp) - R^\perp_\eps(\bp')=O(\eps+|\mu|).
\end{aligned}
\end{equation}

Consider
\begin{equation}\label{eq:res_diff_comp}
\begin{aligned}
&R^\perp_0(\bp)\Big((\cL_\eps(\bp')-(\lambda_*+\eps h))- (\cL_0(\bp)-\lambda_*)\Big)R^\perp_\eps(\bp')\\
=&R^\perp_0(\bp)\bigl(I-P^D_\eps(\bp')\bigr) -\bigl(I-P^D_0(\bp)\bigr)R^\perp_\eps(\bp').
\end{aligned}
\end{equation}
The difference between the left side of \eqref{eq:res_diff_pro} and the right side of \eqref{eq:res_diff_comp} is bounded by $O(\eps+|\mu|)$ using \eqref{eq:diff_P}.
The lemma is proved by applying \eqref{eq:diff_L} to the left side of \eqref{eq:res_diff_comp}, and using
\begin{equation}\label{eq:A-perp-bounds}
\|R^\perp_0(\bp)\|_{H^{-1}_\per(\cC)\to H^{1}_\per(\cC)}\leq C_5, \quad
\|R^\perp_\eps(\bp')\|_{H^{-1}_\per(\cC)\to H^{1}_\per(\cC)}\leq C_5\quad \text{when}\; |\ell|\leq\ell_0,
\end{equation}
which follow from \eqref{eq:res_z} and the choice of $\ell_0$.
\end{proof}

Now we consider all bands in the region $\ell_0<|\ell|\leq\pi$.
\begin{lemma}\label{lem:all_far}
As operators from $H^{-1}_\per(\cC)$ to $H^1_\per(\cC)$ the following estimate holds uniformly for $(\eps,\zeta,h)\in\set_\eps$ when $\eps\to0^+$:
\begin{equation}
\frac{1}{2\pi}\int_{\ell_0<|\ell|\leq\pi}R_\eps(\bp')\,d\ell
=\frac{1}{2\pi}\int_{\ell_0<|\ell|\leq\pi}R_0(\bp)\,d\ell+O(\eps^{1/6}).
\end{equation}
\end{lemma}
\begin{proof}
We only need to show
\begin{equation}\label{eq:A-far}
\begin{aligned}
\|R_0(\bp) - R_\eps(\bp')\|_{H^{-1}_\per(\cC)\to H^{1}_\per(\cC)}=O(\eps+|\mu|).
\end{aligned}
\end{equation}
The global no-fold condition \eqref{eq:global-isolation} implies that there exists a positive constant $C_6$, such that $\|R_0(\bp)\|,\|R_\eps(\bp')\|\leq C_6$ for all $\ell$ satisfying $\ell_0<|\ell| \leq \pi$, because the slice $\{\bp(\ell,0):\ell\in\R\}$ meets $(K_++\Lambda^*)\cup(K_-+\Lambda^*)$ only for $\ell\in2\pi\Z$. Thus the desired result follows from the resolvent identity and \eqref{eq:diff_L}.
\end{proof}

\subsection{The single layer and double layer potential functions in the cell}
\label{sec:cell_pot}
In this section, we will write the layer potentials in terms of traces and conormal derivatives of functions in the fundamental cell $\cC$, and obtain the convergence of the layer potentials using the convergence of the resolvents shown in the earlier sections of this appendix.

We first recall the definition of the conormal derivatives $\mathcal B^{\pm}_\eps$, taken from $\cC^\pm$ with respect to the fixed normal $\bn$.
Suppose $u$ is a $\bp$-quasiperiodic function in the space $H^{1}(\cC\backslash\Gamma)$ which solves
\[(\cL_\eps - (\lambda_*+\eps h)) u=(-\nabla\cdot \bA_\eps\nabla -(\lambda_*+\eps h)) u = f \qquad \text{on}\;\cC\backslash\Gamma,\]
where $f\in L^2(\cC\backslash\Gamma)$. Then the conormal derivative
$\mathcal B^{\pm}_\eps u \in H^{-1/2}(\Gamma)$ is defined by
\begin{equation}
\langle g, \mathcal B^{\pm}_\eps u \rangle_\Gamma =
\mp\Bigl(\langle \bA_\eps\nabla\mathcal E^{\pm} g,\nabla u  \rangle_{\cC^\pm}
-(\lambda_*+\eps h)\langle \mathcal E^{\pm} g,u  \rangle_{\cC^\pm}
-\langle \mathcal E^{\pm} g,f \rangle_{\cC^\pm}\Bigr),
\end{equation}
for each $g\in H^{1/2}(\Gamma)$ that is $\bp$-quasiperiodic. Here $\mathcal E^{\pm}$ are extension operators from $H^{1/2}(\Gamma)$ to $H^1(\cC^\pm)$ whose values vanish near the faces $s_1=\pm\tfrac12$ of $\cC$, and the sign accounts for the fact that the outward normal of $\cC^+$ on $\Gamma$ is $-\bn$. We also require that $\mathcal E^{\pm}$ maps $\bp$-quasiperiodic functions on $\Gamma$ to $\bp$-quasiperiodic functions in $\cC^\pm$.
Define
$g=e^{\ii\bp\cdot\bx} \tilde g$,
$u=e^{\ii\bp\cdot\bx} \tilde u$,
and $f=e^{\ii\bp\cdot\bx} \tilde f$. Then $\tilde u\in H^{1}_\per(\cC\backslash\Gamma)$ satisfies
\[(\cL_\eps(\bp) - (\lambda_*+\eps h)) \tilde u = (-(\nabla +\ii\bp)\cdot \bA_\eps(\nabla+\ii\bp) -(\lambda_*+\eps h)) \tilde u = \tilde f\qquad \text{on}\;\cC\backslash\Gamma.\]
The periodic conormal derivative $\mathcal B^{\pm}_\eps(\bp) \tilde u\in H^{-1/2}_\per(\Gamma)$ can be defined as
\begin{equation}\label{eq:A-weak-normal}
\langle \tilde g, \mathcal B^{\pm}_\eps(\bp) \tilde u \rangle_\Gamma =
\mp\Bigl(\langle \bA_\eps(\nabla+\ii\bp){\mathcal E}^{\pm} \tilde g,(\nabla+\ii\bp) \tilde u  \rangle_{\cC^\pm}
-(\lambda_*+\eps h)\langle {\mathcal E}^{\pm} \tilde g,\tilde u  \rangle_{\cC^\pm}
-\langle {\mathcal E}^{\pm} \tilde g,\tilde f \rangle_{\cC^\pm}\Bigr).
\end{equation}
We observe that
\[e^{\ii\bp\cdot\bx}\mathcal B^{\pm}_\eps(\bp) \tilde u = \mathcal B^{\pm}_\eps u,\quad \bx\in\Gamma. \]
Subtracting the identities \eqref{eq:A-weak-normal} for two sets of data, we also observe that if $\tilde u'$ solves the same problem with $(\bA_0,\bp_0,\lambda_*,\tilde f')$ in place of $(\bA_\eps,\bp,\lambda_*+\eps h,\tilde f)$, then
\begin{equation}\label{eq:A-normal-difference}
\|\mathcal B^{\pm}_\eps(\bp) \tilde u-\mathcal B^{\pm}_0(\bp_0) \tilde u'\|_{H^{-1/2}_\per(\Gamma)}
\leq C\bigl(\|\tilde u-\tilde u'\|_{H^1(\cC^\pm)}+(\eps+|\bp-\bp_0|)\|\tilde u'\|_{H^1(\cC^\pm)}+\|\tilde f-\tilde f'\|_{L^2(\cC^\pm)}\bigr).
\end{equation}

Let $\phi\in H^{-1/2}_{k_+}(\Gamma)$ and $\tilde\phi = e^{-\ii K_+\cdot\bx}\phi$. 
Define an analogue of the single layer potential on $\Gamma$
\begin{equation}\label{eq:single_cell}
\tilde v^\perp_\eps(\bx;\bp'):=\sum_{n\notin N_D} \frac{\tilde u_{n,\eps}(\bx;\bp')\langle\tilde u_{n,\eps}(\bp'),\tilde\phi\rangle_\Gamma} {\lambda_{n,\eps}(\bp')-(\lambda_*+\eps h)},\qquad\bx\in\cC.
\end{equation}
By Remark~\ref{rem:A-resolvents}, $\tilde v^\perp_\eps(\bx;\bp')$ can be represented as
\begin{equation}\label{eq:single_cell_op}
\begin{aligned}
\tilde v^\perp_\eps(\bp')=&R^\perp_\eps(\bp')\delta(\Gamma)\tilde\phi,
\end{aligned}
\end{equation}
where $\delta(\Gamma)\tilde\phi\in H^{-1}_\per(\cC)$ is defined by $\langle \tilde u,\delta(\Gamma)\tilde\phi\rangle_{\cC}=\langle\tilde u,\tilde\phi\rangle_\Gamma$. 
This follows from that both of the functions in \eqref{eq:single_cell} and \eqref{eq:single_cell_op} satisfy
\[[\tilde v_\eps(\bp')] =0,\quad [B^{\pm}_\eps(\bp) \tilde v_\eps(\bp')]=\tilde\phi,\quad (\cL_\eps(\bp) - (\lambda_*+\eps h)) \tilde v_\eps(\bp')|_{\cC \backslash\Gamma}=0. \]
By \eqref{eq:res_diff_pro}, for $|\ell|\leq\ell_0$,
\begin{equation}
\|\tilde v^\perp_\eps(\bp')-\tilde v^\perp_0(\bp)\|_{H^{1}(\cC)}=O(\eps^{1/6})\|\tilde\phi\|_{H^{-1/2}_\per(\Gamma)}.
\end{equation}
This implies
\[\gamma(\tilde v^\perp_\eps(\bp')-\tilde v^\perp_0(\bp))=O(\eps^{1/6})\|\tilde\phi\|_{H^{-1/2}_\per(\Gamma)} \quad\text{in}\;H^{1/2}_\per(\Gamma)\]
and, by \eqref{eq:A-normal-difference}, \eqref{eq:A-perp-bounds} and \eqref{eq:diff_P},
\[\mathcal B^\pm_\eps(\bp')\tilde v^\perp_\eps(\bp')-\mathcal B^\pm_0(\bp)\tilde v^\perp_0(\bp) =O(\eps^{1/6})\|\tilde\phi\|_{H^{-1/2}_\per(\Gamma)}\quad\text{in}\;H^{-1/2}_\per(\Gamma).\]
These two estimates control the contribution of the bands $n\notin N_D$ with $|\ell|\leq\ell_0$ to
the first and the third equations in \eqref{eq:A-four-goals}.

Similarly, let $\psi\in H^{1/2}_{k_+}(\Gamma)$, $\tilde\psi = e^{-\ii K_+\cdot\bx}\psi$, and define an analogue of the double layer potential on $\Gamma$
\begin{equation}\label{eq:double_cell}
\tilde w^\perp_\eps(\bx;\bp'):=\sum_{n\notin N_D} \frac{\tilde u_{n,\eps}(\bx;\bp')\langle \mathcal B^+_\eps(\bp')\tilde u_{n,\eps}(\bp'),\tilde\psi\rangle_\Gamma} {\lambda_{n,\eps}(\bp')-(\lambda_*+\eps h)},\qquad\bx\in\cC.
\end{equation}
For $\bx\in \cC$, $\tilde w^\perp_\eps(\bx;\bp')$ can be represented by
\begin{equation}\label{eq:double_cell_op}
\begin{aligned}
\tilde w^\perp_\eps(\bp')=&R^\perp_\eps(\bp')[\delta(\Gamma)(\mathcal B^+_\eps(\bp'){\mathcal E}^+\tilde\psi) \\
&\qquad- \chi_{\cC\backslash\Gamma}(\cL_\eps(\bp')-(\lambda_*+\eps h)){\mathcal E}^+\tilde\psi] + (I-P^D_\eps(\bp')){\mathcal E}^+\tilde\psi,
\end{aligned}
\end{equation}
where ${\mathcal E}^+\tilde\psi$ is extended by zero to $\cC^-$.
This is because both of the functions in \eqref{eq:double_cell} and \eqref{eq:double_cell_op} satisfy\[[\tilde w_\eps(\bp')] =\tilde\psi,\quad [B^{\pm}_\eps(\bp) \tilde w_\eps(\bp')]=0,\quad (\cL_\eps(\bp) - (\lambda_*+\eps h)) \tilde w_\eps(\bp')|_{\cC\backslash\Gamma}=0. \]
By \eqref{eq:res_diff_pro}, \eqref{eq:diff_L} and \eqref{eq:diff_P},
\begin{equation}
\|\tilde w^\perp_\eps(\bp')-\tilde w^\perp_0(\bp)\|_{H^{1}(\cC\backslash\Gamma)}=O(\eps^{1/6})\|\tilde\psi\|_{H^{1/2}_\per(\Gamma)}.
\end{equation}
Similar to the treatment for $\tilde v^\perp_\eps(\bp')$, we obtain the corresponding estimates for the traces and the conormal derivatives of $\tilde w^\perp_\eps(\bp')-\tilde w^\perp_0(\bp)$, which control the contribution of the bands $n\notin N_D$ with $|\ell|\leq\ell_0$ to the second and the fourth equations in~\eqref{eq:A-four-goals}.

\section*{Data availability}
No data was used for the research described in the article.


\bibliographystyle{elsarticle-num}
\bibliography{references}
\end{document}